# Toward turbulence closure without Reynolds decomposition: momentum transport by vortical disturbances in plane Couette flow

**Tsung-Chow Su (苏宗周)**
Department of Ocean and Mechanical Engineering, Florida Atlantic University, Boca Raton, Florida 33431, United States of America
Correspondence: su@fau.edu

## Abstract

We investigate momentum transport by prescribed initial vortical disturbances in plane Couette flow as a step toward a structure-coordinate formulation. A possible exact reduction of the instantaneous Navier–Stokes equations to ordinary differential equations for vortex strengths and geometry remains future work; it requires the reconstructed velocity and pressure to satisfy momentum balance throughout the flow. Four hairpin-shaped elements and a wavy spanwise tube initialize a divergence-free velocity field between plates of separation $H$ and relative speed $U$. The unsteady Navier–Stokes equations advance the velocity coefficients. Plane and time averaging of the resulting instantaneous momentum flux supplies the transport term in the mean balance. At $Re = UH/\nu = 3000$, where $\nu$ is the kinematic viscosity, adding the spanwise tube increases the magnitude of the downward flux at midgap, averaged over $34 \le t \le 66$ ($t$ is elapsed time in units of $H/U$), by 7.0% or 11.6% relative to the hairpin array alone, depending on placement. Over a finite interval, flux and mean acceleration reconstruct the directly averaged velocity profile to within 0.00095% of $U$ in root-mean-square difference. Independent comparison with direct numerical simulation gives late mean-profile errors of 0.85–1.28% of $U$ for the two placements, with signed two-wall shear errors of −2.8% and +5.0% at 90° and 270°, respectively. At $Re = 10,000$, the finer-grid mean-profile errors are 1.49–1.77% of $U$, and shear is 6.7–9.7% below an interpolated reference. These calculations connect the initial structure geometry to measurable momentum transport. Prediction of drag remains sensitive to resolution and averaging time. The evidence is limited to smooth, plane, zero-pressure-gradient Couette flow in the tested periodic cell; extension to other wall flows is not established.

## I. Introduction

Can a description in terms of vortical structures supply the momentum transport needed to predict a turbulent mean flow? In a Reynolds-averaged formulation the mean momentum equation contains a velocity correlation that requires additional information. We build the initial velocity from flow elements motivated by near-wall regeneration [1,2] and compute the flux from the product of the evolved streamwise and wall-normal velocities. Consider equal areas carrying slow fluid upward and fast fluid downward at equal wall-normal speeds. Their volume fluxes cancel, while the faster descending fluid carries more streamwise momentum toward the wall.

The initial geometry allows a controlled comparison. We first evolve a four-hairpin array, then examine how adding a wavy spanwise tube at either of two placements changes momentum transport. The structure parameters specify the initial velocity. The subsequent unknowns are coefficients of the three-dimensional velocity field. We use three tests of increasing physical demand: measure how the initial arrangement changes flux, check whether that flux accounts for the finite-time mean momentum balance, and compare the resulting profile and drag with independent data.

Plane Couette flow is driven by relative motion of parallel plates. Throughout this paper the gap $H$ is the full distance between the plates, and $U$ is their speed difference. The Reynolds number is $Re = (U \times H)/\nu$, where $\nu$ is the fluid kinematic viscosity. There is no imposed mean pressure gradient. Periodicity along the plates makes it possible to average over both horizontal directions and relate the mean streamwise acceleration directly to the wall-normal variation of total shear. We compare the resulting velocity and wall stress with published direct numerical simulations (DNS) and laboratory measurements [3–11].

Coherent structures and earlier models. The connection between near-wall streaks, their lifting and bursting, and turbulent transport was established in the visualization studies of Kline et al. [13]. Robinson [14] reviewed evidence for coherent motions in wall turbulence; the vortex-identification criterion of Jeong and Hussain [12] helps distinguish rotation from shear. The regeneration cycle in shear flows [1,2] connects streamwise vortices, streak amplification and nonlinear regeneration. Hairpin packets observed in boundary layers can organize into larger motions [15], while the review of Jiménez [16] emphasizes that wall turbulence contains several interacting families of structures, not a universal population of persistent individual hairpins.

The attached-eddy hypothesis of Townsend [17] led to statistical wall-turbulence models in which eddy shape, population and size distributions predict velocity correlations and spectra. Perry and Chong [18] connected hairpin-like eddies to mean and spectral statistics; Perry and Marušić [19] extended the framework to pressure-gradient boundary layers using distinct wall and wake structures. Marusic and Monty [20] review its predictive successes and assumptions. Chandran, Monty and Marusic [21] introduced additional eddy families, including non-self-similar superstructures, to represent scales missed by the conventional hierarchy. Hutchins and Marusic [22] found very long meandering motions and evidence of their influence near the wall. Jiménez [23] cautions against extrapolation from limited Reynolds numbers and discusses outer-flow modulation of the near-wall region.

The particularly close comparison is Shen et al. [24], who construct multiscale wall turbulence using hierarchically arranged hairpin packets calibrated to flow observations and statistics, and also use those constructed fields as initial conditions for DNS. Thus neither analytical hairpins nor the subsequent evolution of a constructed velocity field by Navier–Stokes is new in itself. The present work asks a different, narrower question: how does the placement of one wavy spanwise tube relative to a fixed hairpin array change the direct, signed transport in an unsteady Couette calculation? The initial field is not calibrated to reproduce a target stress or spectrum. A matched tube-free control, transient rather than stationary momentum reconstruction, and separate comparison of the profile and wall derivative quantify that response. The resolved velocity coefficients evolve under the nonlinear equations; the calculation does not prescribe eddy populations during evolution or supply a fitted Reynolds-stress closure. It is not a demonstration of superior predictive accuracy or computational efficiency over attached-eddy or other reduced-order approaches.

The longer-term distinction sought here is a dynamical description in which admissible structure coordinates and their rates are obtained from the instantaneous momentum equation, rather than an assumed statistical hierarchy. That distinction is a research objective, not a result of these calculations. The next subsection specifies the condition that an element-coordinate representation would have to satisfy.

## Time-dependent vortex coordinates and the condition for an exact reduction

Consider the height of a hairpin crown. If height is an independent coordinate, changing it at fixed values of the other coordinates produces a particular velocity variation throughout the gap. Its unknown rate multiplies that variation in the fluid acceleration. Each independent strength, position or shape parameter enters the same way. The exact-reduction hypothesis is that a single set of rates at each instant can account for the full acceleration at every point, subject to the prescribed plate motion.

In the proposed reduction the unknowns are the element coordinates. With the parameter vector $a(t_d)$, write $u = u_b + F(x; a)$. The time derivative contains $\sum_j (\partial F/\partial a_j)\dot{a}_j$. Substitution in momentum gives equations for the rates, for example by projecting the momentum residual onto the admissible velocity variations. The size of the residual left outside that space tests whether the chosen elements can represent the motion. Here x is the position vector, $t_d$ is dimensional time, u is the total velocity, $u_\beta$ is the linear Couette velocity and F is the disturbance. The vector a collects the element parameters, j labels one parameter and a dot denotes differentiation with respect to $t_d$.

For a steady base velocity and a sufficiently smooth family of admissible fields, the condition on these rates can be written in dimensional form as

$$\sum_j (\partial F/\partial_j a)\,{}_j\dot{a} = -(u \cdot \nabla)u - \nabla p/\rho + \nu \nabla^2 u .$$

The equality must hold at every position and time, with a pressure compatible with the wall conditions. Geometrically, the pressure-corrected acceleration must lie in the span of the admissible parameter variations along the trajectory. If the rates are determined by a closed ODE system and this identity holds from the prescribed initial field, integrating those ODEs reconstructs an exact solution for that initial condition over the interval of validity. With only a projection onto the variations, a component of acceleration can remain outside their span. Equation (1) measures that defect; small numerical values quantify an approximation, while an identity establishes exactness.

In the calculations reported below, the element geometry specifies the initial field and the solver advances velocity coefficients. No evolution equation for independent vortex strengths, positions or shapes has been solved in these runs. They supply a reference trajectory and transport statistics against which a future implementation of the element-coordinate ODEs can be tested.

**Root-mean-square error and local vortex geometry.** Let $\rho$ denote fluid density, $\nu$ kinematic viscosity, p pressure, and V the volume of one periodic cell. Write $\partial/\partial t_d$ for the dimensional time derivative, $\nabla$ for the spatial gradient operator, $\nabla^2$ for the Laplacian, and $|r|$ for the Euclidean length of the defect vector. In dimensional laboratory coordinates define the momentum defect $r$ and its volume root-mean-square (RMS) by

$$r = \partial_{t_d} u + (u \cdot \nabla)u + \rho^{-1}\nabla p - \nu \nabla^2 u, R_V = \left(V^{-1}\int_V |r|^2 dV\right)^{1/2}. \tag{1}$$

$R_V$ has units of acceleration. A separate maximum at the walls detects a localized error that a volume average can hide. For the Couette velocity comparison we instead take the RMS of the **mean velocity difference** across the gap and divide by the wall-speed difference. That dimensionless profile error answers a different question from the momentum audit.

For incompressible flow let $L = \nabla u$, $S = (L + L^T)/2$ and $\Omega = (L - L^T)/2$. The second invariant $Q = (\|\Omega\|_F^2 - \|S\|_F^2)/2$ measures the local excess of rotation over strain, with $\|S\|_F^2 = \sum_{ij} S_{ij}^2$. For example, linear Couette shear has finite vorticity but $Q = 0$. A positive-$Q$ surface can therefore help distinguish rotation-dominated regions from background shear [12]. Its extent depends on the chosen level. We use vorticity magnitude to show the initial elements and positive-Q surfaces to visualize the evolved flow. Here L has components $\partial u_i/\partial x_j$ in the three Cartesian directions. S and $\Omega$ are its symmetric strain-rate and antisymmetric rotation tensors. Q has units of inverse time squared. The superscript T denotes transpose, and the subscript F denotes the Frobenius norm. Vorticity is the curl of velocity, $\omega = \nabla \times u$.

**From velocity to drag.** Average the computed streamwise velocity over the periodic directions and a stated time interval in Couette flow. For a Newtonian fluid at the flat no-slip wall, $\bar{\tau}_w = \rho \nu \partial_y \bar{u}|_w$ in the increasing-$y$ convention. Compare the entire profile and the wall derivative independently. A small profile error integrated through the layer can coexist with a sizable error in its slope at the wall. Here the bar denotes averaging over the horizontal plane and time window, the subscript w denotes evaluation at a wall, and $\partial y$ denotes differentiation in the direction from the stationary plate toward the moving plate. In the wall-stress formula, u is the dimensional streamwise velocity.

# II. Methods

## A. Couette geometry and construction of the initial velocity

Use Cartesian coordinates x along the plate motion, y normal to the plates and z across the motion. The corresponding velocity components are u, v and w. The stationary plate is at $y = 0$ and the moving plate at $y = H$. Both impose no slip and no penetration. In dimensional form the undisturbed streamwise velocity is $U y/H$. Adding a divergence-free disturbance that vanishes at both plates preserves the wall velocities.

We use two types of flow element in the present study. Four hairpin-shaped disturbances form a staggered array, with the shoulders of the downstream pair narrowed. The second element is a wavy spanwise tube. Its center varies in streamwise position and height as it crosses the array. Figures 1 and 2 show the single hairpin and the assembled geometry. Figure 3 shows the vorticity computed from the stored initial velocities. We add the resulting disturbance to linear Couette flow. For other flow systems we will introduce elements suited to their geometry, boundary conditions and mechanisms of momentum transport.

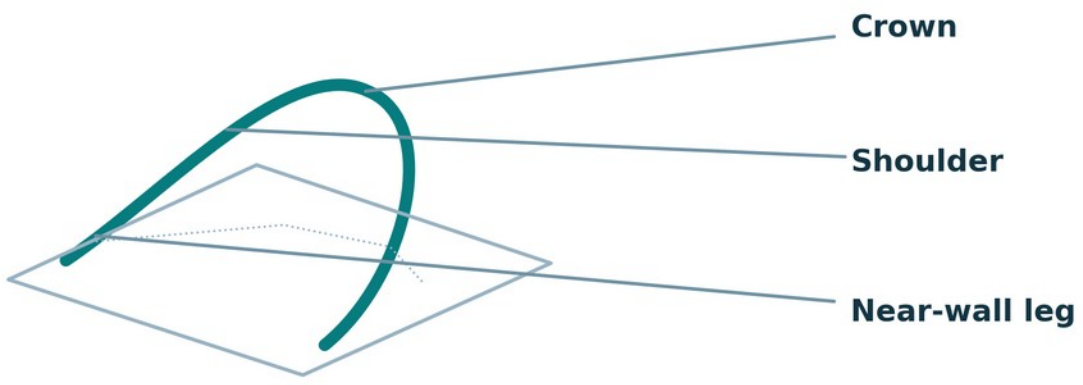

**Hairpin velocity field**

$$\mathbf{u}_h = \sum_{n,m} \hat{\mathbf{u}}_{nm}(y) e^{i(k_x x + k_z z)}$$

$$\hat{v} = h(y), \qquad \hat{u}_{\parallel} = i h'(y)/|\mathbf{k}|$$

For one nonzero horizontal Fourier mode, continuity fixes the parallel velocity. A separate transverse component supplies swirl.

Figure 1. One hairpin template. Two legs meet at the crown. The dotted line is the wall projection. The velocity $u_h$ is a sum of Fourier modes indexed by n and m. A hat denotes a coefficient. For wavevector $k = (k_x, k_z)$, $\hat{v} = h(y)$ is the normal coefficient and $\hat{u}_{\parallel}$ the parallel coefficient. The prime denotes differentiation in y and i is the imaginary unit. Section II A.1 gives the wall-root and shoulder corrections.

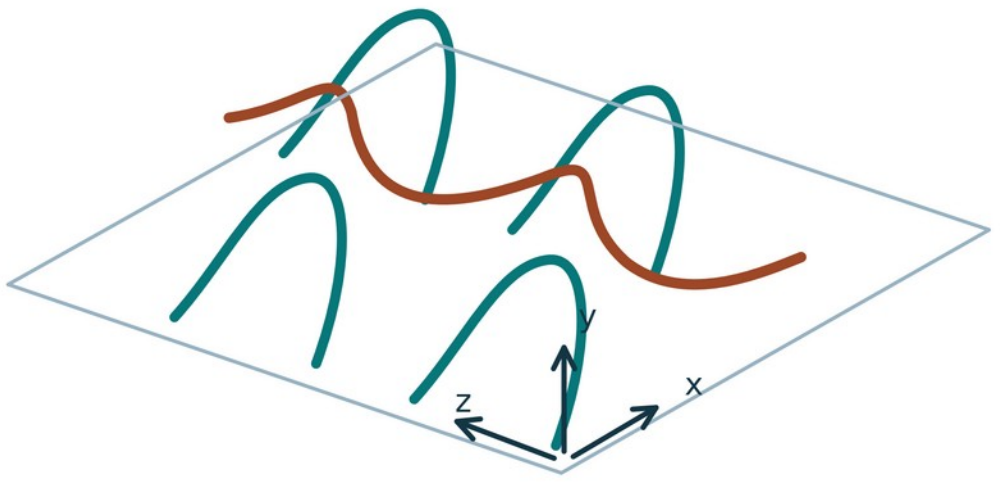

**Wavy spanwise tube**

$$\mathbf{c}(z) = (2 + 0.65\cos\theta,\ 0.32 - 0.12\sin\theta,\ z)$$

$$\theta = \pi(z - 1.5 - \Delta z)/2$$

$$\mathbf{t} = d\mathbf{c}/dz, \qquad \mathbf{b}_{\text{raw}} = \nabla \times (g\mathbf{t})$$

Orange traces the center of the envelope. Its strength varies across the core through the wall-weighted function g in Eq. (4).

Figure 2. Four hairpins and one wavy spanwise tube, shown at the 90° placement. The envelope center c(z), its tangent t, the scalar envelope g and the initial tube velocity before projection are defined in Eqs. (3) and (4). Lengths are in units of H. Hairpin centerlines and radii are schematic, with heights enlarged for visibility.

## A.1 Hairpin array and wall-root corrections

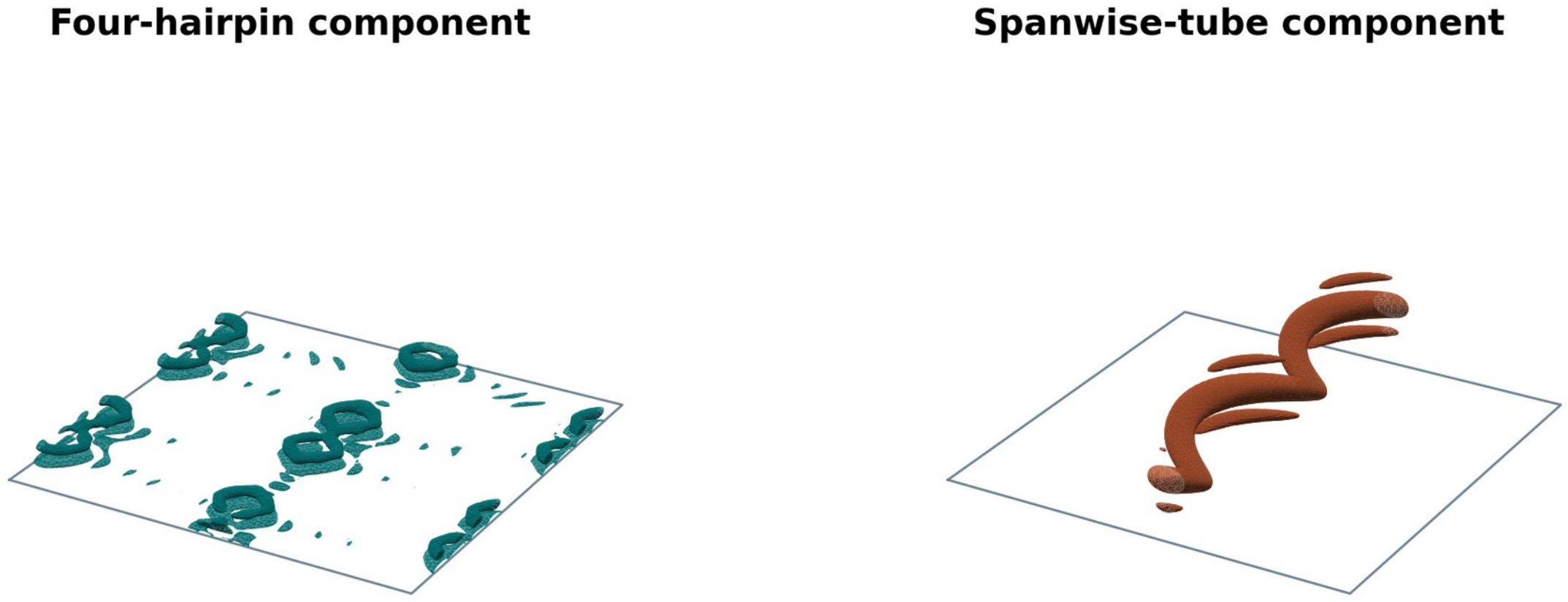

**Figure 3. Three-dimensional fields actually supplied to the solver.** Here the subscript “component” denotes the complete velocity field of either the hairpin array or the tube. Each surface shows $|\nabla \times u_{component}|$ at 28% of its own maximum before wall repair. We reconstructed each component from its archived Fourier coefficients, differentiated in Fourier and wall-normal polynomial coordinates, and extracted a constant-magnitude surface. Both panels use the same viewing direction and one periodic horizontal cell. Structures cut by an edge continue through the opposite edge. Separate thresholds expose the weaker tube. Surface area or color across panels does not measure relative circulation. These are instantaneous seed fields. Establishing a connected vortex line would require integrating the vorticity direction in the combined field.

## Four wall-compatible templates

The horizontal periods are $8H$ in both directions. With lengths in units of H, let n and m be integer Fourier indices, k = ($k_x$, k_z) the horizontal wavevector and i the imaginary unit. A prime on h denotes its height derivative. In the sketch, û denotes the vector coefficient of the hairpin velocity. Define $\kappa = \pi/4$ and $(k_x, k_z) = \kappa(n, m)$. The precursor expands each elementary velocity in horizontal Fourier functions and polynomials of height. In a mode with vertical-velocity polynomial $h(y)$, continuity fixes its horizontal longitudinal component to $i h'/|k|$. A perpendicular horizontal component supplies the independent swirl. Real parts and the sine/cosine spanwise parity produce the paired legs. The horizontal mean is stored separately from translated, oscillatory modes.

The precursor corrects the velocity around selected wall roots with a compact horizontal streamfunction. Let ψ be the patch streamfunction, s its horizontal polynomial’s linear coefficient vector and B its quadratic coefficient matrix. Locally $(u_p, v_p, w_p) = (\partial_z \psi, 0, -\partial_x \psi)$. In local horizontal coordinates $r$, the radial factor is $[1 - |r|^2/R^2]_+^6$. It multiplies a linear-plus-quadratic polynomial $s \cdot r + r^T B r/2$, with $s$ and the symmetric part of $B$ obtained from the wall vorticity and its local Jacobian. The height factor is $y[1 - (y/h_p)^2]_+^p[1 - 1.4(y/h_p)^2]$. The precursor uses $R = 0.65$, $h_p = 0.15$, $p = 3$ and adds $240I$ to the symmetric Jacobian. A reflected patch supplies the companion root. The construction sets a wall velocity trace and adjusts the near-wall field. It does not determine a material tube radius. Here r measures horizontal displacement from a root, R and $h_p$ are the horizontal radius and height of the patch, p is its taper exponent, I is the identity matrix and $[f]_+$ means max(f, 0).

For copy j, $X_j$ and $Z_j$ are its streamwise and spanwise offsets in units of H. Copies of the projected template are translated by multiplying each Fourier coefficient by $\exp[-i(k_x X_j + k_z Z_j)]$. The precursor places half-amplitude copies at $(0,0),(0,4),(4,2.25),(4,6)$. The latter two receive the paired shoulder-width deformation. A compact displacement at opposite shoulders has opposite spanwise signs. The four ordered pairs are $(X_j, Z_j)$. For a scalar displacement envelope or bump $b$ translating a field $h$ in direction $d$, its first-order solenoidal shape variation is

$$-b(d\cdot\nabla)h-(d\cdot\nabla b)h+d(h\cdot\nabla b). \tag{2}$$

Project the summed shoulder changes and remove their horizontal mean. If $S$ is the stored width field at the first downstream member, the pair is $S_p=S[1+\exp(-i3.75k_z)]$. Subtract $0.06\,min(\|S_{bend}\|,\|S_{width}\|)S_p/\|S_p\|$ from the precursor array. This sign specifies narrowing. In the archived coefficient convention the multiplier of $S_p$ is −0.0414915. The shape derivative is used only to prepare the initial field. Subsequent evolution retains nonlinear advection. The bend and width subscripts identify the two reference shape-variation fields used for normalization. The norm is the square root of the volume mean of velocity magnitude squared. Its evaluation uses Chebyshev quadrature in height and Fourier conjugate-pair weights in the spanwise direction. This gives 0.0414915 for the magnitude of the paired-width multiplier.

**What enters the production solver.** The array and tube are separate complex vector fields of shape $31\times16\times29\times3$, ordered by signed streamwise index, nonnegative spanwise index, descending height and velocity component. Both horizontal zero modes are identically zero in the supplied seeds. Thus the plane mean before the viscosity-dependent repair is exactly $y\,e_x$. The solver adds the linear profile once. Here $e_x$ is the unit vector along the motion of the upper plate.

## A.2 The wavy spanwise tube

Let $x,y,z$ denote coordinates scaled by $H$. The center of the envelope for the stored tube, after a further whole-tube translation $\Delta z$, is given by Eq. (3). The phase $\theta$ advances by $2\pi$ over one spanwise wavelength. The subscript c denotes the center of the envelope.

$$\theta=\frac{\pi}{2}(z-1.5-\Delta z),\, x_c=2+0.65\cos\theta,\, y_c=0.32+0.12\cos(\theta+\pi/2). \tag{3}$$

The streamwise and vertical excursions have wavelength $4H$. The vertical maximum and the streamwise maximum are separated by one quarter wavelength *within* the tube. By contrast, the run labels 90° and 270° translate this entire geometry relative to the four hairpins by $\Delta z=1$ and $3$, respectively. These are placement labels: the whole-tube spanwise translations are 1H and 3H, respectively. Both retain the same internal phase difference of $\pi/2$ between streamwise and vertical waves. The initial envelope ranges from $y/H=0.20$ to 0.44.

With $t=(dx_c/dz,dy_c/dz,1)$, the tangent to the center curve, define the vector potential as g times that tangent. Here g is the scalar envelope and the subscript “raw” denotes the tube velocity before projection and normalization. The streamwise factor is periodic and near its peak approximates a Gaussian of width $0.30H$. The wall-normal width is $0.12H$.

$$g=[y(1-y)]^2\exp\left[\frac{\cos(\kappa(x-x_c))-1}{(0.30\kappa)^2}-\frac{(y-y_c)^2}{2(0.12)^2}\right],\, b_{raw}=\nabla\times(gt). \tag{4}$$

The double zero of $g$ makes the raw velocity vanish at both plates. In the precursor, sample each plane at $40\times40$, retain the modes through 13 in each direction, remove the horizontal mean, apply the wall-compatible projection, adopt the negative orientation, and normalize its kinetic-energy norm to the baseline tube. Apply the stored $1.5H$ offset only once. In production the stored tube already contains that offset, orientation and normalization. Only the further run-specific shift is applied. In Eq. (5) a hat denotes a horizontal Fourier coefficient, $F_0$ is the assembled initial disturbance before wall repair, and $\Delta z$ is the additional spanwise offset expressed in units of H.

$$\widehat{F}_0(n,m,y)=\widehat{A}(n,m,y)+e^{-ik_z\Delta z}\widehat{B}(n,m,y). \tag{5}$$

In Eq. (5), A denotes the narrowed hairpin array and B the stored tube velocity. The cross term in their combined kinetic energy depends on relative placement. The precursor reproduces the stored tube coefficients. Subtracting the old tube and applying the paired width change recovers the narrowed array. The early array-only control at $Re = 3000$ (code 999) uses A alone. The subsequent evolution follows Eq. (6).

## B. Evolution by the unsteady Navier–Stokes equations

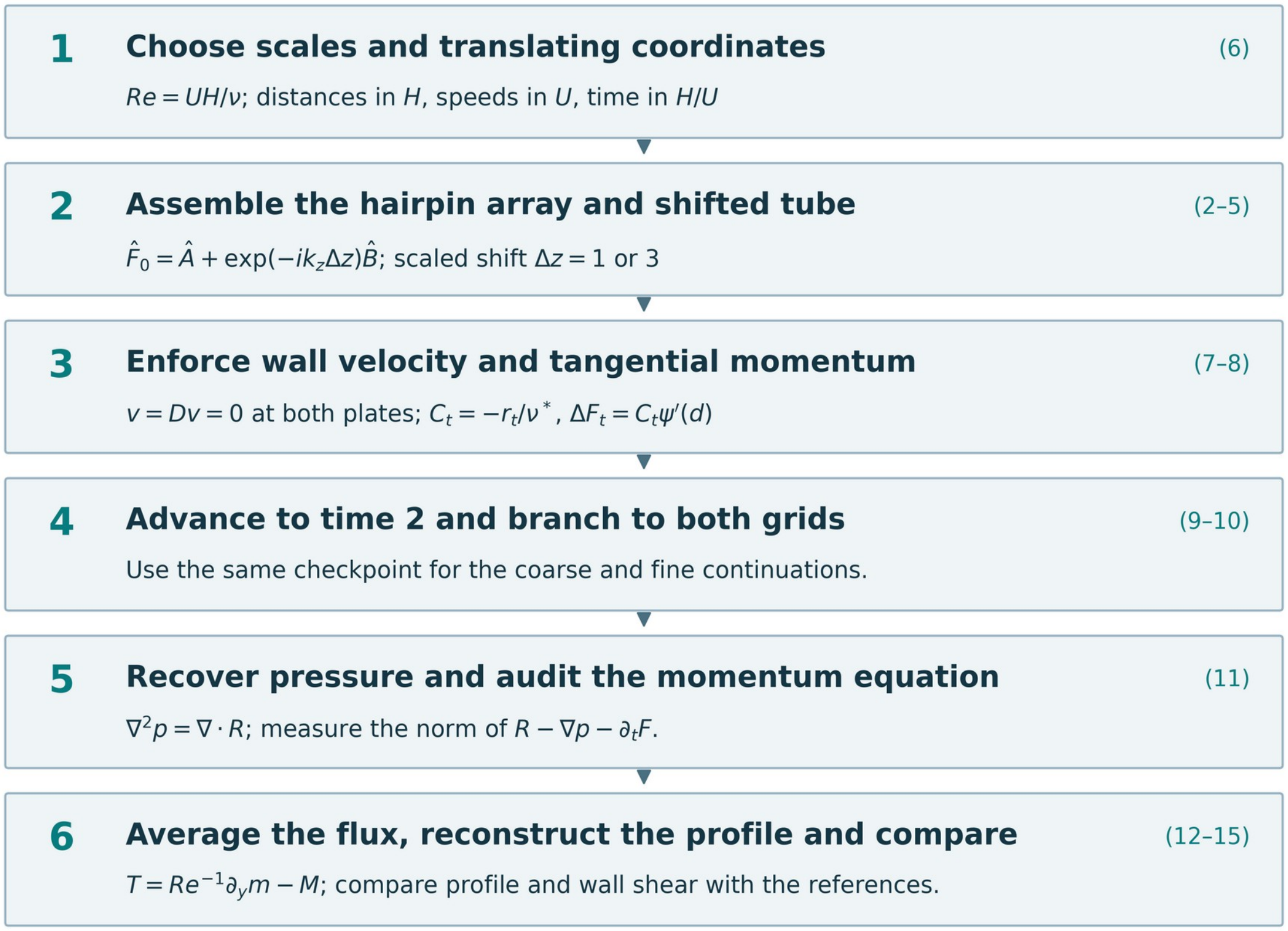

Figure 4. From initial conditions to benchmark comparisons. Lengths are scaled by the plate separation H and velocities by the plate-speed difference U. The Reynolds number is $Re = (U \times H)/\nu$, where $\nu$ is kinematic viscosity. The hat indicates a horizontal Fourier coefficient. The wall compatibility correction and the independent momentum audit are specified in Eqs. (8) and (11), respectively.

## Governing equation in the translating frame

Figure 4 summarizes the calculation. The lower wall is fixed and the upper moves at $U$. Take $H, U, H/U, \rho U^2$ as units of length, velocity, time and pressure. In the evolution equations, x, y and z are distances divided by H, $t = t_d U/H$ is dimensionless elapsed time, velocity is divided by U, and p is pressure divided by $\rho U^2$. The symbol $t_d$ denotes dimensional elapsed time throughout. The plotted height y/H denotes dimensional height divided by H. In any retained original figure label tU/H, the left-hand t is the dimensional $t_d$ and the plotted quantity equals the dimensionless t used in the text. Likewise, a reported time of 2 means $t_d = 2H/U$. The 90° and 270° case labels in plots and archived filenames denote placements, not different internal wave phases. The horizontal period is 8H in each direction. Mean pressure gradients and body forces are zero. Laboratory velocity components are stored in streamwise coordinates translating at a prescribed speed $c = 0.47816355$ in units of $U$. For $u = y e_x + F$, the working equation in those coordinates is

$$\partial_t F = -[(y - c)e_x + F] \cdot \nabla F - F_y e_x - \nabla p + Re^{-1} \nabla^2 F, \nabla \cdot F = 0. \tag{6}$$

Here $F_y$ denotes the wall-normal velocity component. Translation changes the advecting velocity. The laboratory wall speeds remain 0 and 1, and the disturbance vanishes on both plates. The translating coordinate is $\xi = x - ct$ in a consistent set of units. The unit vector $e_x$ points along plate motion. Subscripts x, y and z on F select its velocity components.

## B.1 Solenoidal discretization and wall compatibility

### Solenoidal basis and evaluation of products

For horizontal wavevector $k \neq 0$, let $\ell$ and $s$ denote the horizontal velocity components parallel and perpendicular to $k$. Let $D$ denote the wall-normal differentiation matrix. With $v$ the normal velocity, continuity gives

$$i|k|\ell + Dv = 0, \ell = iDv/|k|, v \in span\{y^2(1-y)^2 T_j(2y-1)\}. \tag{7}$$

The double zero imposes $v = Dv = 0$ and hence zero longitudinal velocity at each wall. For $s$, start from $y(1-y)T_j$ and use the null space of its second derivative at both walls. The horizontal mean tangential velocities use the single-zero basis without that curvature restriction. The mean normal velocity is zero. No slip therefore holds as a kinematic condition even when a tangential momentum defect remains. $T_j$ is the Chebyshev polynomial of the first kind of degree j. The magnitude of k is the horizontal wavenumber.

Use Chebyshev–Lobatto heights $y_j = (1 + \cos(j\pi/N))/2$ and quadrature weights exact for the interpolating polynomial. Orthogonalize the basis in that weighted inner product. For each nonzero horizontal mode, project the pair $(v, \ell)$ together, with mass contributions from both $v$ and $Dv/|k|$. This preserves continuity. Horizontal differentiation multiplies by $ik_x$ or $ik_z$. Wall-normal derivatives act on the polynomial representation. Evaluate nonlinear products in physical space on a padded horizontal mesh of at least $3K+1$ points per direction and transform back to cutoff $K$. Here N is the wall-normal polynomial degree (N + 1 nodes), K is the largest retained Fourier index in either horizontal direction, and r is the number of wall-normal trial functions before additional constraints.

### Initial correction of tangential momentum at the walls

Both plates have constant prescribed velocity, so the tangential acceleration at either wall vanishes. Let R denote advection, base-shear coupling and viscous diffusion on the right of Eq. (6), before subtraction of the pressure gradient. Recover pressure from the normal equation and evaluate the tangential defect $r_t = (R - \nabla p)_t$ there. A local solenoidal lift alters the second normal derivative while preserving wall velocity and first derivative. For distance $d$ into the fluid at the relevant wall, set

$$\psi(d) = d^3(1-d)^4 G_7(1-2d)^4/6, C_t = -r_t/\nu^*, \Delta F_t = C_t \psi'(d), \tag{8}$$

where $\nu^* = 1/Re$ and $G_7$ is the normalized Fejér polynomial of order seven in Eq. (8). The polynomial is $G_7(x) = \left[1 + 2\sum_{j=1}^{6}(1 - j/7)T_j(x)\right)/7$. Add the normal component obtained from $D\Delta v = -ik \cdot \Delta F_t$. At the treated wall $\psi' = \psi'' = 0$ and $\psi''' = 1$. The opposite-wall factor localizes the lift. Recompute pressure after each correction. The driver allows ten evaluations/updates and stops early when the sampled maximum is below $10^{-10}$. This tolerance is a stopping criterion for the initial repair. The long-run wall residual is measured separately. The subscript t in this correction selects the two tangential components. $C_t$ sets the correction amplitude, $\Delta F_t$ and $\Delta v$ are the changes to tangential and normal velocity, and primes on $\psi$ are derivatives with respect to distance d.

## B.2 Time integration and the independent momentum audit

For $0 \le t \le 2$ use $K = 28$, 73 wall-normal nodes, rank 42 and $\Delta t = 0.0125$. Advance projected advection by Adams–Bashforth with a first-order first step and handle viscosity by a Crank–Nicolson-type implicit modal solve. With $N$ denoting advection including the base-shear coupling, the startup update is schematically

$$\left(I - 1/2\,\Delta t\, L_w\right) F^{n+1} = P\left[F^n + 1/2\,\Delta t\, L_s F^n + \Delta t \left(3 N^n - N^{n-1}\right)/2\right]. \tag{9}$$

$L_s$ denotes the differentiated viscous term and $L_w$ the weak-form viscous operator. The first step uses $N^0$. The solve includes the mass matrix of the solenoidal basis. Resample the $t = 2$ checkpoint in Fourier and Chebyshev coordinates, then project it onto each continuation space. A superscript on the advection operator denotes its evaluation at the indicated time level. Table I identifies the two continuation grids. Here I is the identity operator, P projects onto the discrete divergence-free velocity space, $\Delta t$ is the time step and the superscript n labels the time level.

**Table I. Numerical resolution after the checkpoint at t = 2. The rank is the number of wall-normal trial functions before additional constraints. The time step is expressed in units of H/U.**

| Grid | Cutoff K | Nodes N + 1 | Rank r | $\Delta t$ |
| --- | ---: | ---: | ---: | ---: |
| Coarse | 16 | 37 | 22 | 0.125 |
| Fine | 22 | 49 | 30 | 0.0625 |

Both continuation methods evaluate convection as the average of its strong advective and weak conservative forms. The base-shear term is included once. At stage s, $N^s$ is the current nonlinear advection evaluation. The three successive pairs of stage weights $(a, b)$ are $(8/15, 0)$, $(5/12, -17/60)$ and $(3/4, -5/12)$. For the long histories define $d = (a + b)\Delta t$ and $G = a N_s + b N_{s-1}$. At each stage solve

$$\left(I - d L_w / 2\right) Y = P\left(F_s + \Delta t\, G / 2\right), F_{s+1} = 2Y - F_s. \tag{10}$$

Restore Fourier conjugacy on the $k_z = 0$ plane at each stage. The earlier histories through 66 use the same stage weights with a strong explicit-side viscous derivative. The long histories restart at 2 using the matched weak operator on both sides. Splicing an early history to a long one at 66 would change the trajectory. The two continuations through 66 provide an overlap comparison. In Eq. (10), s labels the stage, G combines successive advection evaluations, d is the weighted stage duration and Y is the intermediate velocity.

**Independent pressure and momentum.** Interpolate the velocity to the audit grid with horizontal cutoff $2K$ and wall-normal polynomial degree $2r + 16$. Here the cutoff controls the highest retained horizontal Fourier index. Construct $R$ from the full unprojected translating-frame velocity equation. For each nonzero mode solve the pressure equation below. Its normal-derivative condition applies at y = 0 and 1. A hat denotes the horizontal Fourier transform.

$$\left(D^2 - |k|^2\right) \hat{p} = \widehat{\nabla \cdot R}, D\hat{p} = \hat{R}_y, r = R - \nabla p - \dot{F}. \tag{11}$$

For the mean mode use the normal momentum equation directly for $D\,p$. Compare against the instantaneous projected right-hand side. Record the volume RMS (square root of the volume mean of the sum of squared components), peak sampled tangential residual on both walls, maximum wall velocity defect and divergence RMS, at intervals $\Delta t = 16$ (dimensional interval 16H/U), starting at $t = 2$ and at the endpoint. Small divergence alone cannot quantify the momentum residual. The y subscript on R identifies its wall-normal component. The dot on F denotes the numerical rate of change. The residual in Eq. (11) has the opposite sign to the dimensional defect in Eq. (1), giving the same norm after scaling.

## C. Momentum transport, flow diagnostics and comparisons

### C.1 Mean velocity, shear and disturbance energy

In Eq. (12), all coordinates, velocities, time and fluxes are dimensionless. Denote the dimensional velocities by $u_d$ and $v_d$ (so $u = u_d/U$ and $v = v_d/U$). Let angle brackets denote the average over x and z at fixed y and t, $m = \langle u \rangle$, and $M = \langle u v \rangle$. Because $\langle v \rangle = 0$, the Fourier inner product of disturbance $u$ and $v$ yields the same $M$. Average the streamwise equation at fixed height. Periodic horizontal divergence terms drop out and the remaining flux gives

$$T = Re^{-1} m_y - M, \partial_t m = \partial_y T, T(1) - T(0) = \frac{d}{dt} \int_0^1 m\, dy. \tag{12}$$

At each wall $M = 0$. Record the two derivatives with the same increasing-$y$ convention, retaining the wall identity. The stresses have positive magnitudes in the runs reported here. Use their equal-weight mean for a two-wall reference and the lower value alone for a lower-wall reference. Tractions exerted on the two bounding surfaces have opposite normal orientations. In Eq. (12), $m_y$ is the derivative of dimensionless plane-mean streamwise velocity with respect to dimensionless height. $M = \langle u\, v \rangle$ is the dimensionless signed convective flux in the increasing-y direction. The dimensional flux per unit mass is $\langle u_d\, v_d \rangle = U^2 M$; the dimensional momentum flux per unit area is $\rho \langle u_d\, v_d \rangle = \rho U^2 M$, and the dimensional total shear is $\rho U^2 T$. A positive wallward flux toward the lower plate is $-M$ (dimensionless) or $-\rho U^2 M$ (dimensional stress). Where a flux is reported in units of $U^2$, it is the dimensional flux per unit mass divided by $U^2$, not a stress. The arguments 0 and 1 identify the stationary and moving walls, respectively. The plane halfway between the plates is $y/H = 0.5$.

For a window $[a, b]$, use trapezoidal time weights on samples spaced by 0.25. Let $I g(y) = \int_0^y g(s)\, ds$, $A g = I g - y I g(1)$, and $\alpha(y) = [m(y, b) - m(y, a)]/(b - a)$. An overbar on a plane-averaged quantity denotes its mean over this time interval. Double integration of (12) with wall velocities 0 and 1 gives a separate internal reconstruction of the time mean.

$$\overline{m}_{rec} = y + Re\, A\, \overline{M} + Re\, A(I \alpha). \tag{13}$$

Omitting the last term gives the stationary reconstruction. Their discrepancy measures the effect of retained mean acceleration. Compare each reconstruction to the directly averaged velocity. The plane and layer budgets can agree well even with a finite volume momentum defect. Here I integrates a test profile g from the lower plate to height y, and the operator A subtracts the straight line joining the integrated endpoints. The function $\alpha$ is the mean acceleration over the window [a, b]. The subscript rec denotes the reconstructed profile.

With volume average $\langle \cdot \rangle_V$, the kinetic energy balance of the disturbance about *linear Couette flow* is

$$E = 1/2 \langle |F|^2 \rangle_V, P_e = -\langle F_x F_y \rangle_V, \varepsilon = Re^{-1} \langle |\nabla F|^2 \rangle_V, \dot{E} = P_e - \varepsilon. \tag{14}$$

Compare the measured endpoint energy change to the integrated production minus dissipation. $P_e / \varepsilon$ is evaluated as the ratio of the window-mean production and dissipation. A value near unity indicates approximate balance. It alone cannot establish convergence of either wall stress or the velocity profile. E is kinetic energy per unit mass in units of $U^2$, $P_e$ is production by the base shear and $\varepsilon$ is viscous dissipation, both in units of $U^3/H$.

Use windows of duration 32. The first matched comparison is 34–66. The late common coarse comparison is 162–194. For both grids at $Re = 5000$–10,000 use the final window 226–258. Interpolate the mean profiles to 301 equally spaced heights and evaluate the squared error by Simpson quadrature. With velocities in units of $U$ and $\tau^* = \tau / (\rho U^2)$, report

$$e_u = 100\sqrt{\int_0^1 \left(\overline{m} - m_{ref}\right)^2 d\,y},\; e_\tau = 100\left(\overline{\tau}^* / \tau_{ref}^* - 1\right). \tag{15}$$

The subscript ref identifies the published reference. The profile error $e_u$ is the root-mean-square difference between the two mean velocities across the plate separation, expressed as a percentage of U. The signed wall-stress error $e\tau$ uses the reference stress as its denominator.

## C.2 Benchmark data and matching conventions

Table II identifies the source units and which wall or walls enter each comparison. For a centered-frame source with plates moving at $\pm U_w$ and half-separation $h$, our scales are $U = 2U_w$ and $H = 2h$, so $Re = 4U_w h/\nu$. With $u_\tau = \sqrt{\left|\tau_w\right)/\rho}$ and $Re_\tau = u_\tau h/\nu$, the normalized stress is $\tau^* = \left(2Re_\tau/Re\right)^2$. The centered mean velocity $u$ becomes $m = \left(u/U_w + 1\right)/2$ in the stationary-wall frame. The superscript + denotes wall-relative velocity in friction-velocity units. Reference 3 uses $C_f = \left|\tau_w\right)/\left(\rho U_w^2/2\right)$, giving $\tau^* = C_f/8$. In the Tsukahara database [4,9] the same letters have different definitions. There, $h$ is the entire separation and $U_w$ is the relative wall speed. Its $Re_w = U_w h/\nu$ therefore equals our $Re$. At $Re = 3000$ its domain is $44.8H \times H \times 12.8H$ in $x, y, z$. Ours is $8H \times H \times 8H$.

**Table II. Comparison data by Reynolds number. Wall stress is expressed in units of $\rho U^2$. Source-specific wall, velocity and length conventions are given for each case.**

| Our $Re$ | Shear reference in outer units | Mean-velocity reference and qualification |
|---:|---|---|
| 1500 | Tsukahara et al. [3], Fig. 2. Digitized $C_f \simeq 0.01053$ gives $C_f/8 \simeq 0.0013165$. | Digitized Fig. 1(a), original label 375. Convert coordinate and velocity. The source admits bands roughly $30H$ apart. |
| 3000 | Tsukahara et al. [4,9]. Square $u_\tau/U = 0.0346257712$. | Cubic spline of Cou3000_A with exact endpoint velocities. Box $44.8H \times 12.8H$ in $x, z$. Laboratory estimate [11], Re = 750 in half-gap/half-speed units (Re = 3000 here), is a second comparison. |
| 4000 | Maia & Cavalieri [5], Table 1. $Re_\tau = 66.2$ at original $Re = 1000$. | The archive supplies a matched stress only. |
| 5000 | Hariharan [8], lower wall only, $\left(146/5000\right)^2$. Bech et al. [6], nearby at 5200, $\left(164.4/5200\right)^2$. | Use lower wall for [8], two-wall mean for [6]. Horizontal boxes about $2.75H \times 1.88H$ and $15.7H \times 6.3H$, respectively. |
| 6000 | Lee & Moser [7], R0093_100PI. $\left(0.0619417/2\right)^2$. | Scale $y/h$ by 1/2 and lower-wall $U^+$ by $0.0619417/2$. Add $\left(0.5, 0.5\right)$, spline and reflect with $m\left(1 - y\right) = 1 - m\left(y\right)$. |
| 7000–10,000 | Same-$Re$ stress at 8000 from the unforced C2 DNS [10]. Other target stresses interpolate DNS anchors. | All profiles above 6000 interpolate the 6000, 8600 and 12,800 curves. A matched drag at 8000 does not supply a matched profile. |

**Interpolation.** Choose bracketing $Re_1, Re_2$ independently for each observable. At a common outer coordinate use $q = \left(1 - \lambda\right)q_1 + \lambda q_2$, where $\lambda = \log\left(Re/Re_1\right)/\log\left(Re_2/Re_1\right)$. Here q is the requested reference value, $q_1$ and $q_2$ are its two source values, and $\lambda$ is the fractional distance between their Reynolds numbers on a logarithmic scale. For a profile this operation is performed separately at each height. Stress anchors include 8000. Profile anchors skip it. Tokyo’s Cou8600_C_ver2 and Cou12800_A [9] have markedly different horizontal periods, $44.8H \times 12.8H$ and $3.2H \times 1.6H$. An interpolated curve carries that domain difference as well as an unquantified interpolation error.

The $Re = 1500$ source is digitized from a plotted curve. Its line width contributes reading uncertainty. The interpolated benchmarks also inherit uncertainty from the spacing and domain sizes of the source cases.

## C.3 Instantaneous fields and persistence of rotating regions

We replay the long, coarse-grid branch at $Re = 1500$, 3000, 4000, 5000 and 6000 for the 90° placement. At selected times from 2 through 194 we retain the complex velocity coefficients as well as the scalar energy. Spatial differentiation uses the solver’s Fourier wavenumbers in the periodic directions and its wall-normal differentiation matrix. We restore the unit base shear before evaluating $Q$. For visualization we interpolate to 49 equally spaced heights and transform the Fourier coefficients onto a $64 \times 64$ periodic horizontal grid. Elapsed time is in units of $H/U$. Streamwise position is reported in the translating coordinate $\xi$ of Eq. (6). In the sections, $\omega_x$ is the streamwise component of vorticity and $\delta u = u - \langle u \rangle$ is the local departure from the instantaneous plane mean. The symbol $\delta$ marks a departure used for this diagnostic after the velocity has been computed. The signed product $-\delta u\, v$ measures wallward transport relative to that mean at the lower plate.

For the short-time persistence test at $Re = 3000$ we sample every 0.25 time units from 2 to 8. At time 2 we select the largest face-connected region above a stated $Q$ threshold, counting nodes on the uniform visualization grid and joining neighbors across both periodic boundaries. At each successive time we choose the component maximizing the ratio of intersecting to combined node counts with the preceding region. We end the track if that ratio falls below 0.10. We repeat the calculation at two thresholds. This definition measures geometric continuity in the translating frame. A merger can preserve a track while changing which fluid occupies it.

For the three added cases we verify each saved field at ten common times against the archived disturbance energy and the full plane-averaged streamwise velocity and momentum-flux profiles. All instantaneous comparisons use the same outer units, coarse continuation grid, 90° tube placement and translating frame. The two-placement mean profiles and stresses use the same late interval, $162 \le t \le 194$. For $Re = 10,000$ we replay the coarse, 90° continuation to 258 and retain full velocity fields at 2, 18, 194 and 258. At each saved time we compare the disturbance energy and the wall-normal profiles of mean streamwise velocity and convective momentum flux with the original archive.

# III. Results

## A. Instantaneous structure and momentum transport

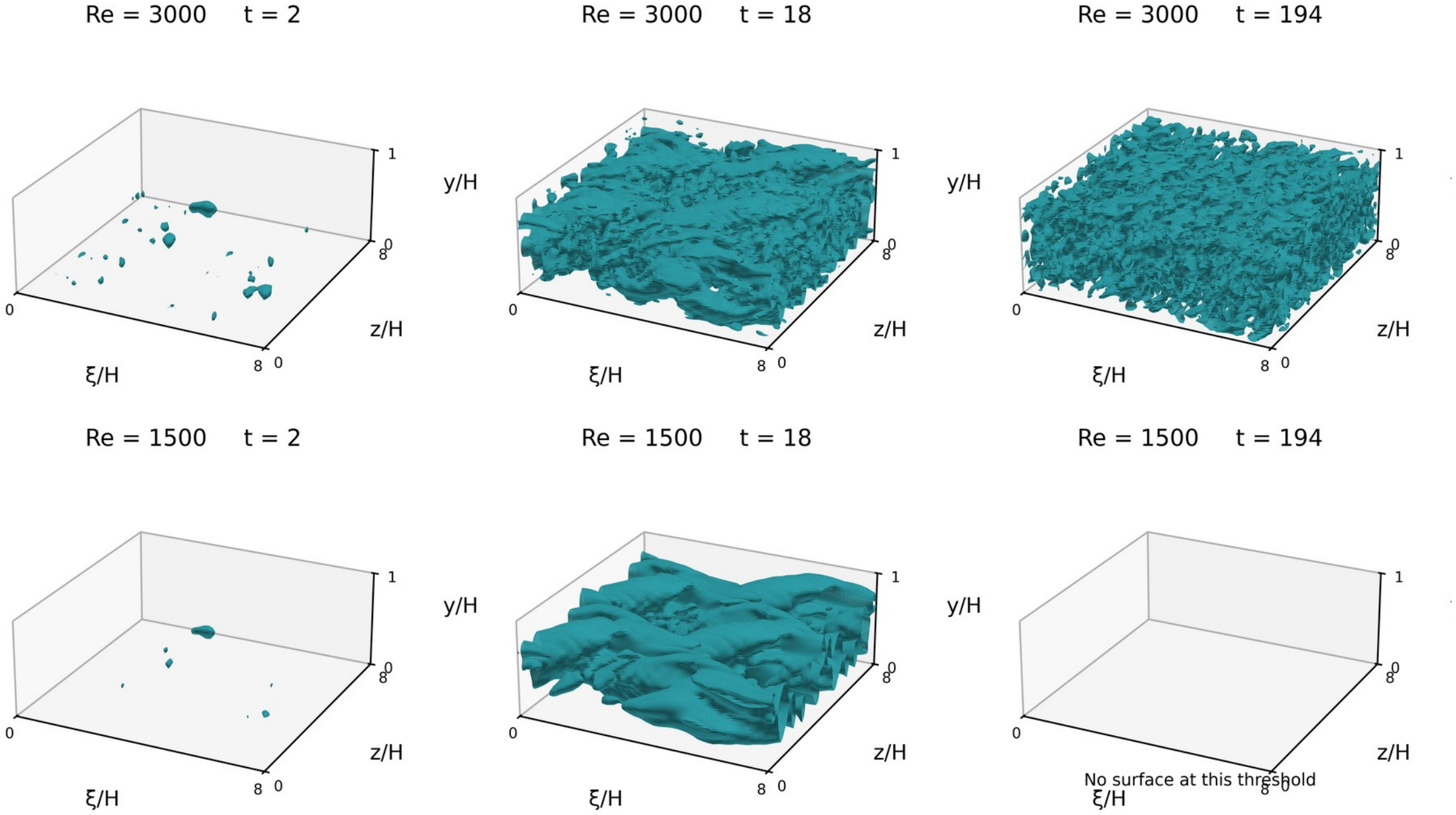

Figure 5. Instantaneous surfaces of $QH^2/U^2 = 0.05$ from the total velocity at dimensionless times 2, 18 and 194 at the 90° placement, for Re = 3000 and 1500. Each box spans 8H × 8H horizontally and H vertically. Wall-normal height is enlarged for visibility. Features cut by a horizontal boundary continue periodically. Color indicates surface orientation. The surfaces depict the computed flow after initialization.

Figure 5 compares the two Reynolds numbers. At Re = 3000, the fraction of the gap volume above the displayed threshold changes from 0.16% at t = 2 to 28.1% at 18 and 28.7% at 194. At Re = 1500 it reaches 19.8% at 18 and occupies 0.0% at 194. At the late time the higher-Reynolds-number field retains regions above this threshold, while the lower-Reynolds-number field has fallen below it throughout the box. A single snapshot cannot identify the ancestry of a rotating region.

At Re = 3000 the largest initial component at $QH^2/U^2 > 0.025$ can be followed through all 24 successive snapshot pairs from t = 2 to 8. The smallest consecutive overlap ratio is 0.55. Repeating the test at 0.05 also gives a continuous track, with minimum overlap 0.51. The two thresholds select different initial regions and sizes. This evidence supports persistence over six time units under the specified tracking rule. It does not establish material identity of a hairpin over the late averaging window.

## Instantaneous velocity, vorticity and flux

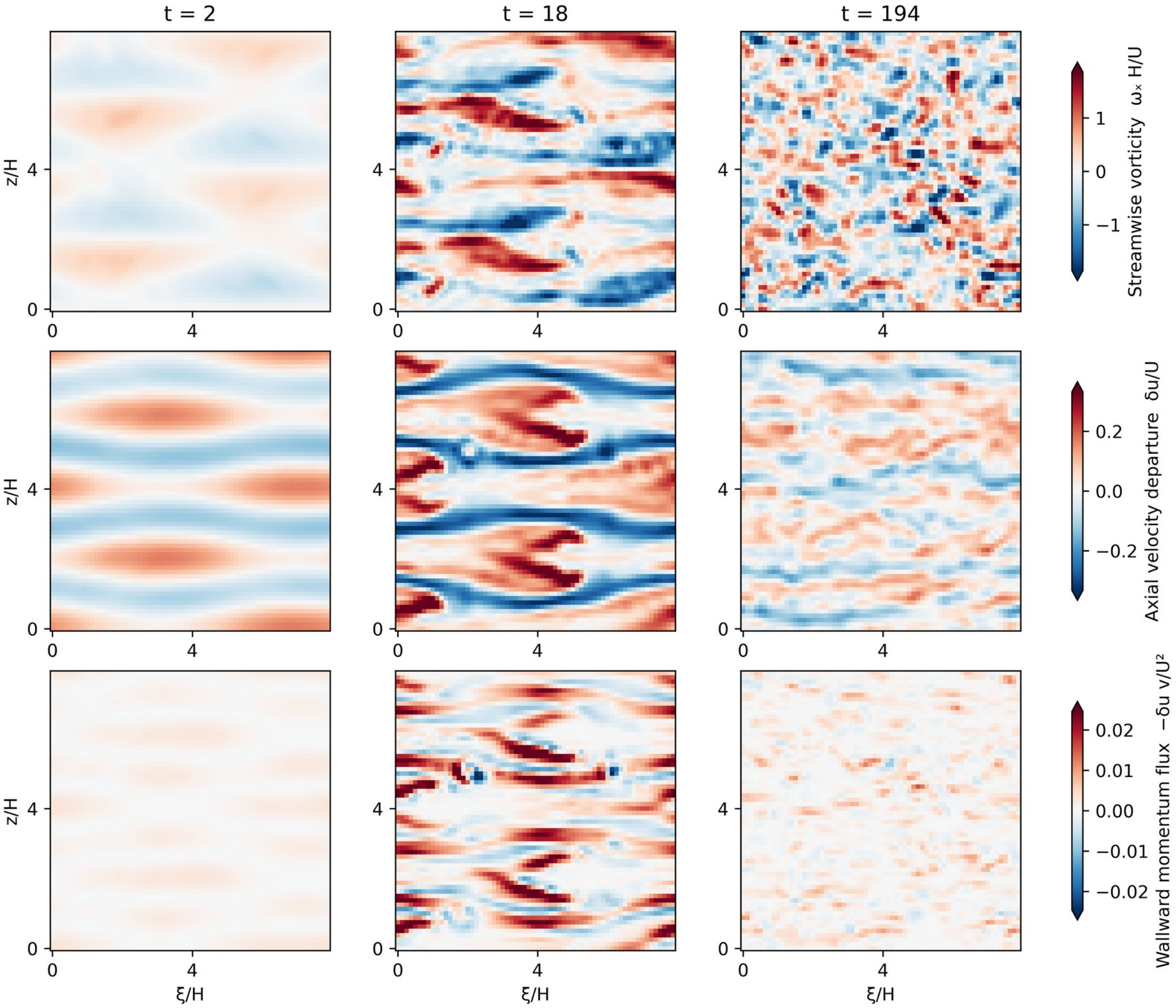

Figure 6. Horizontal sections at $y/H = 0.25$, $Re = 3000$, 90° placement. Rows show signed streamwise vorticity, the axial velocity departure $\delta u$ from its instantaneous plane mean, and $-\delta u\, v$. Positive values in the last row indicate downward transport of axial momentum relative to that mean. Each row uses a common symmetric color scale across all times, clipped at the pooled 99th percentile of absolute values. Coordinates translate with the solver.

Figure 6 resolves the transport into signed local contributions. Opposite signs of streamwise vorticity distinguish neighboring regions of counter-rotation. To interpret their transport, the velocity departure must be paired with the wall-normal velocity at the same location. Both rising slower fluid and descending faster fluid give positive $-\delta u\, v$. Averaging the last row over the full plane gives the downward flux at this height because the plane mean of $v$ vanishes. The tube-free control below tests how the added element changes that flux halfway between the plates.

At $t = 194$, descending faster fluid contributes 0.567 and rising slower fluid contributes 0.606 to the plane-averaged downward flux, in units of $10^{-3}U^2$. Opposing motions contribute −0.268, leaving a net flux of 0.904 (before rounding). The regions above the Q threshold in Figure 5 account for 31% of this signed net flux at this height and instant.

## Three-dimensional rotation at Re = 4000, 5000 and 6000

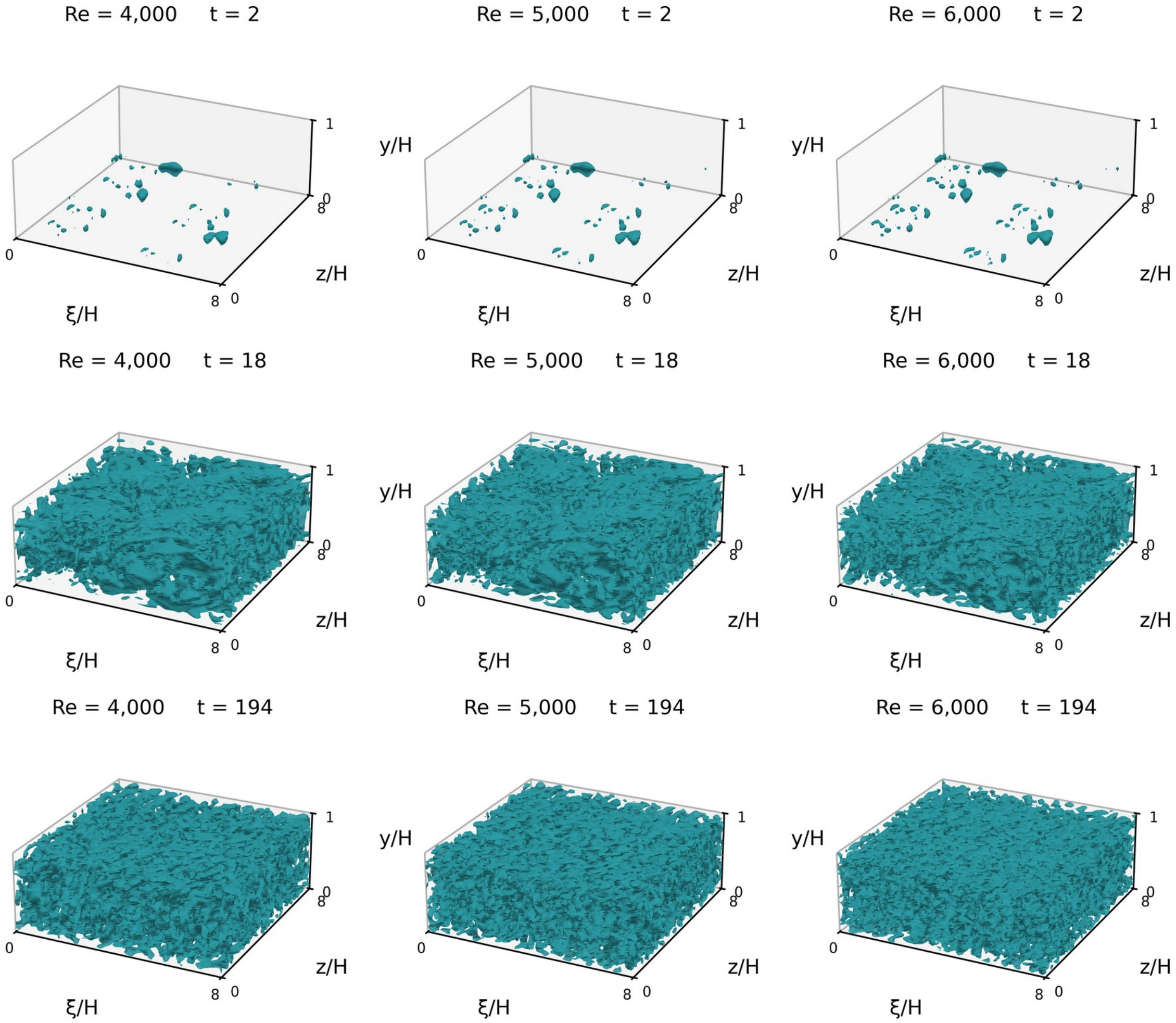

Figure 7. Instantaneous rotation-dominated regions from the total velocity. Columns give Reynolds number and rows give elapsed time. Every panel uses $QH^2/U^2 = 0.05$, the 90° placement, the same $8H \times 8H$ horizontal cell, and the same view as Figure 5. The vertical coordinate $y/H$ spans the separation between the plates and is enlarged for visibility.

Figure 7 compares the three higher Reynolds numbers at a common rotation threshold. At $t = 18$ the volumes above the threshold occupy 31.6, 34.2 and 35.9% of the domain at Re = 4000, 5000 and 6000, respectively. At $t = 194$ the corresponding fractions are 33.6, 35.0 and 35.7%. For this placement the occupied fraction increases with Reynolds number at both times. This differs from the 90° case at 1500, in which the entire late field falls below the same threshold. The fractions describe occupied volume at the stated instants. Measuring a change in the lifetime of individual vortices would require tracks across successive fields.

## Velocity, vorticity and transport at the same height

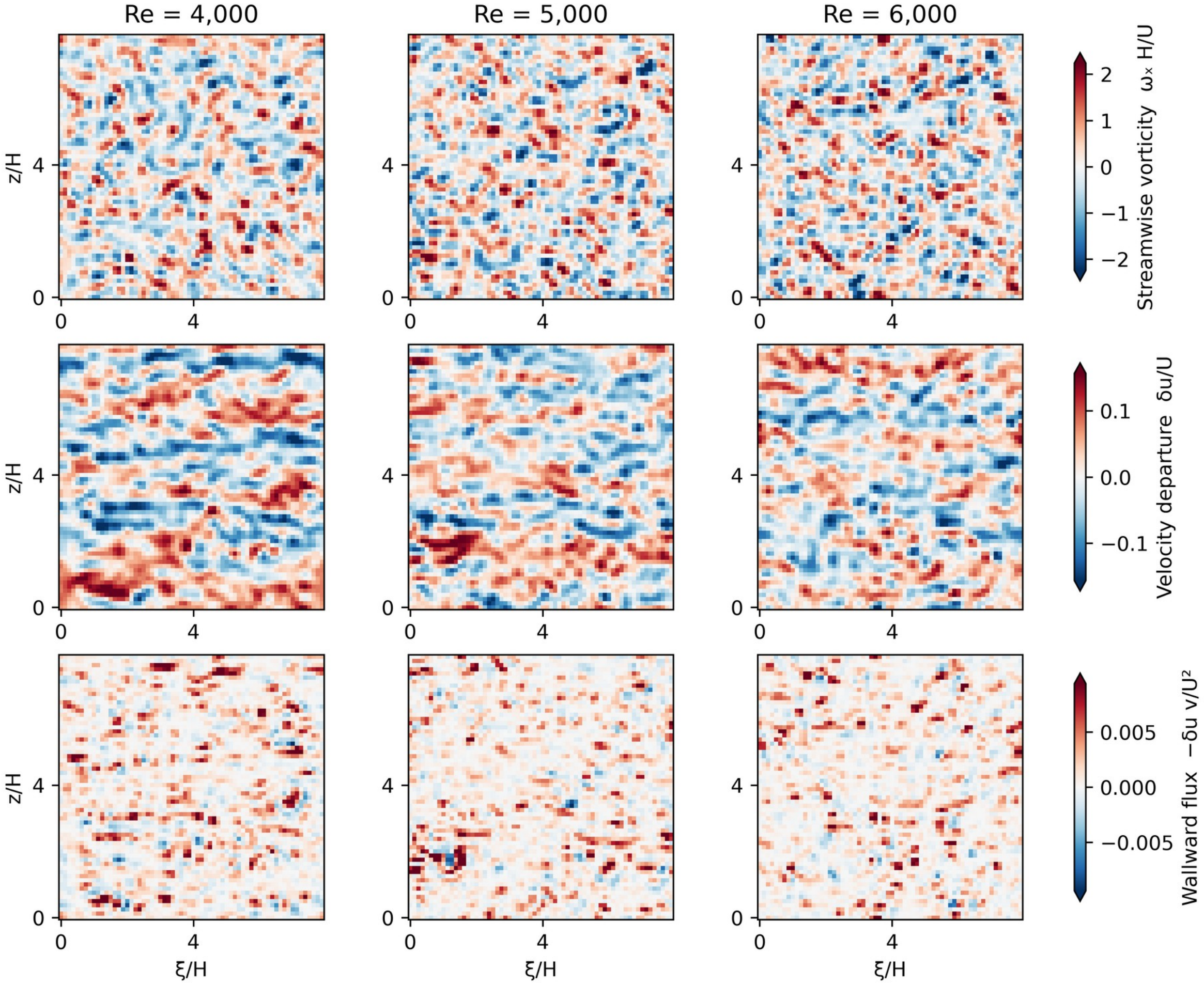

Figure 8. Instantaneous fields at $y/H = 0.25$ and $t = 194$, for the three Reynolds numbers and 90° placement of Figure 7. Within each row, all three panels use a common symmetric scale set by the pooled 99th percentile of absolute values in these late fields. Red in the bottom row denotes wallward transport relative to the plane mean. Color saturation is for display only. Reported averages use the full field.

Figure 8 resolves the late fields in a plane parallel to the plates. At this height the plane RMS values of streamwise vorticity, in units of $U/H$, are 0.76, 0.82 and 0.84. The corresponding signed plane-mean wallward fluxes are 0.899, 0.864 and 0.794 in units of $10^{-3}U^2$. At this instant, stronger streamwise vorticity accompanies a smaller net wallward flux as Reynolds number rises. Vorticity measures local rotation, while the signed flux depends on how often and how strongly fast fluid descends or slow fluid rises. Equal elapsed time permits a controlled snapshot comparison. The late time averages in Table III provide the comparison of drag.

## B. Mean flow and wall shear

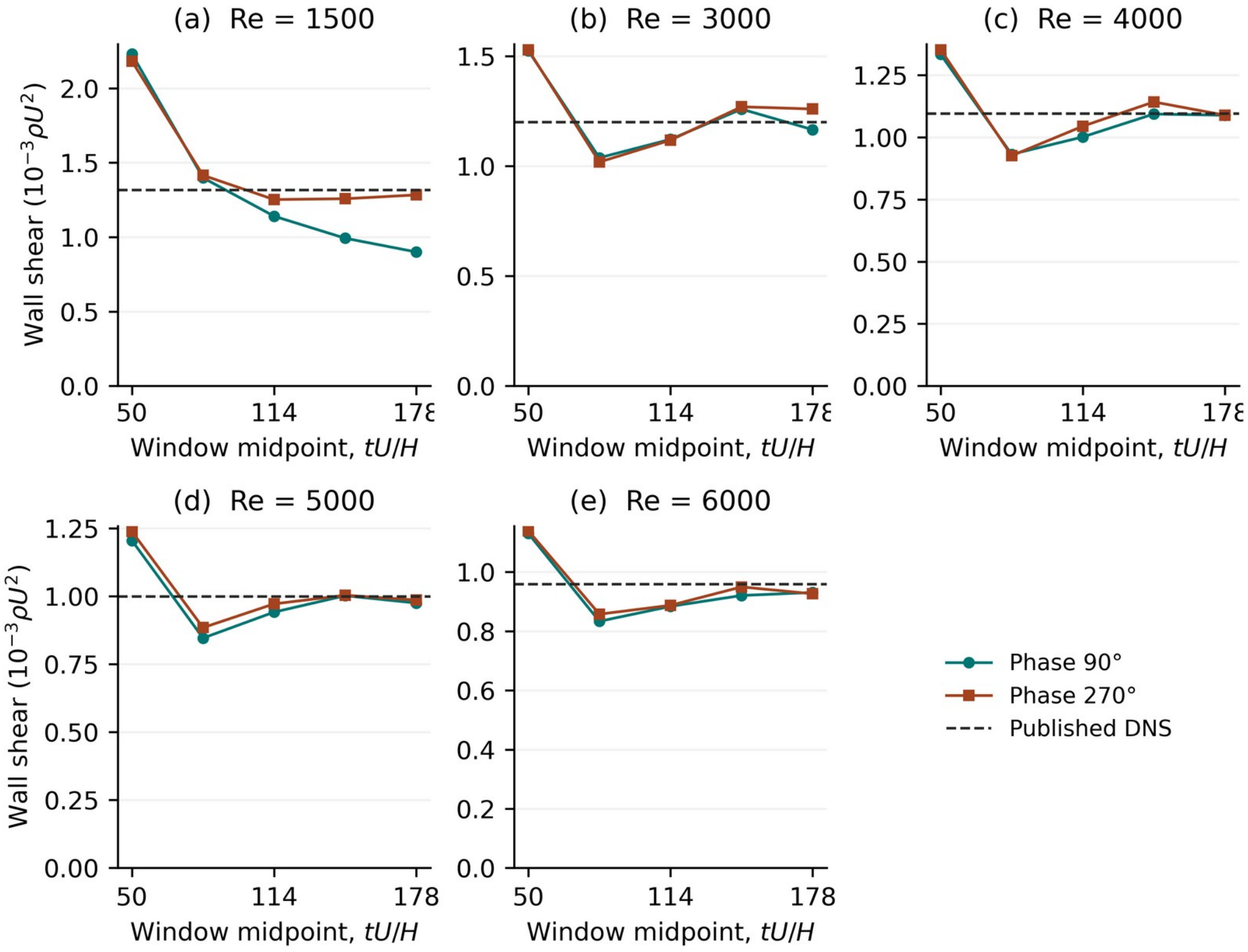

Figure 9. Two-wall mean shear on the coarse grid. Each point represents $32H/U$ and is plotted at the window midpoint. Dashed lines show the reference stresses from Table II, including the digitized value at 1500 and the nearby 5200 reference for the 5000 case.

**Table III. Mean shear, signed reference error, mean-profile error and production-to-dissipation ratio on the coarse grid, $162 \le t \le 194$. Ranges span both initial tube placements.**

| Re | $10^3\,\tau^*$ | Shear error (%) | Profile RMS (% of U) | $P_e / \varepsilon$ |
| ---: | ---: | ---: | ---: | ---: |
| 1500 | 0.900–1.283 | −31.6 to −2.5 | 0.64–4.38 | 0.81–1.01 |
| 3000 | 1.165–1.259 | −2.8 to +5.0 | 0.85–1.28 | 0.98–1.00 |
| 4000 | 1.089 | −0.6 | — | 1.00–1.01 |
| 5000 | 0.975–0.986 | −2.4 to −1.3 | — | 1.01–1.02 |
| 6000 | 0.926–0.931 | −3.4 to −3.0 | 1.08–1.24 | 0.98–1.01 |

Dashes in Table III mark cases without a reference profile. At Re = 1500 the 90° case loses disturbance energy and its production falls to 81% of dissipation. At 4000 the shear crosses the benchmark during evolution.

Figure 9 shows how shear changes over successive windows. In Table III the late two-wall mean is $0.001089\rho U^2$ at Re = 4000 for both placements, about 0.6% below the matched reference. At 5000 it is $0.000975$–$0.000986\rho U^2$, or 1.3–2.4% below the nearby 5200 reference. At 6000 it is $0.000926$–$0.000931\rho U^2$, or 3.0–3.4% below the matched reference. Shear normalized by $\rho U^2$ decreases in both series. The Reynolds-number mismatch at 5000 limits comparison of the errors.

## B.1 Mean velocity and the stress at each wall

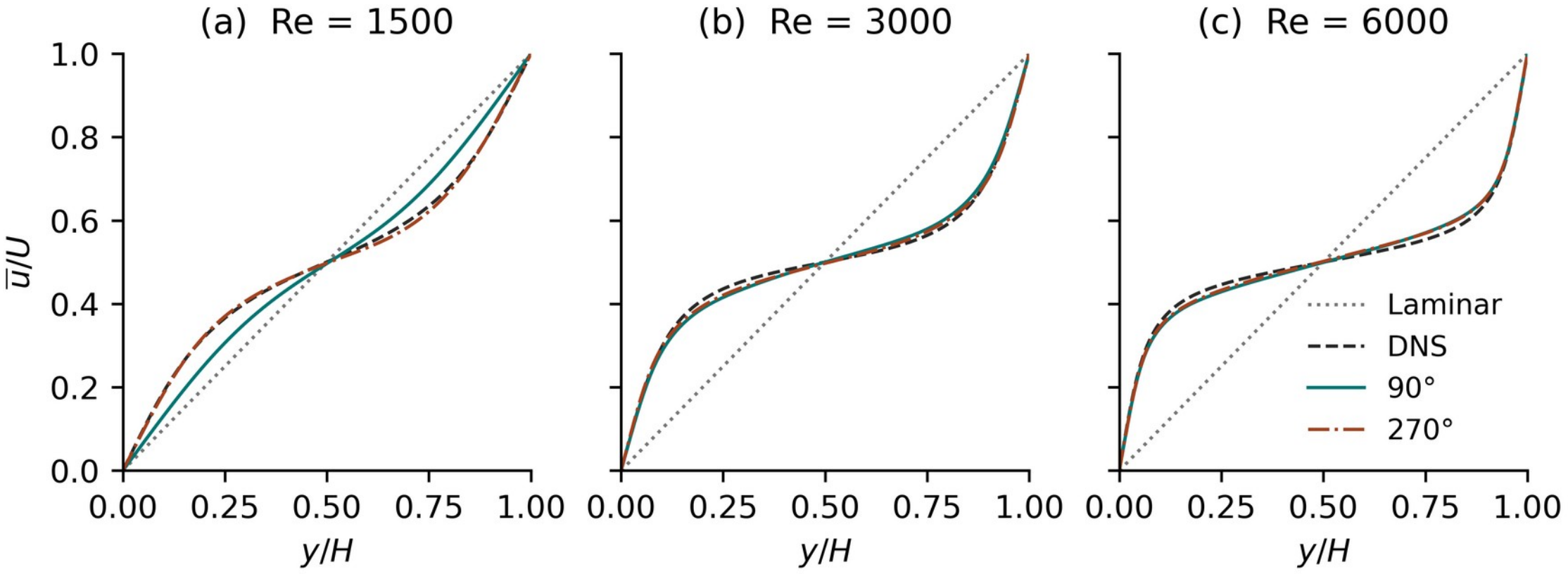

**Figure 10.** Mean velocity over 162–194 against matched profiles at 1500, 3000 and 6000. The dotted line is laminar Couette flow.

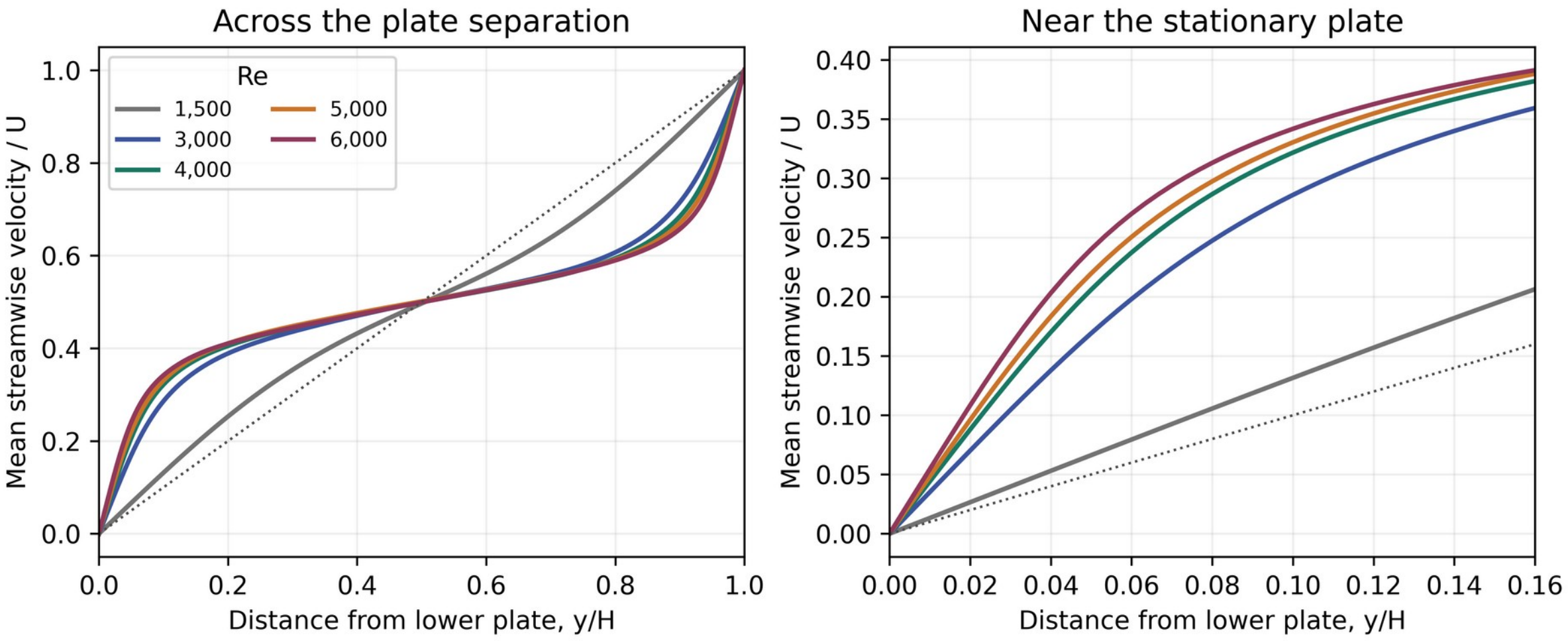

Figure 11. Calculated profiles for all five Reynolds numbers on the same coarse grid, with the 90° initial placement and the same averaging interval as Figure 10. The right panel enlarges the region next to the stationary plate. The dotted line gives the linear Couette profile.

Figure 10 compares the profiles with DNS, and Figure 11 includes the two cases without matched reference profiles. At $y/H = 0.10$, the 90° mean velocity rises from $0.322U$ at 4000 to $0.330U$ at 5000 and $0.342U$ at 6000. The corresponding values at 270° are $0.322U$, $0.328U$ and $0.345U$. Both placements therefore give the same ordering. The profiles at 4000 and 5000 are simulation results. The benchmark archive used here supplies profile errors at 1500, 3000 and 6000.

## How the reference affects the comparison

**Worked comparison at 3000.** The DNS stress is $0.0346257712^2 = 0.00119894$. The 90° two-wall mean of approximately 0.001165 gives a −2.81% error. The 270° mean of approximately 0.001259 gives +5.02%. The early fine-grid profile was already within about 2.5% of $U$ while shear was approximately 30% high. The early tube-free run produced similar drag. The finite-window comparison concerns both placement and elapsed time.

A separate laboratory comparison at Re = 3000 [11] uses $Re = 750$ in half-gap, half-speed units (four times this Reynolds number in our full-gap, relative-speed convention). Its approximate $Re_\tau = 50$ gives $\tau^* \simeq 0.00111$. At Re = 3000 the late simulated two-wall stresses (0.001165 and 0.001259 in outer units) are about 5–13% above this approximate experimental estimate. The simulated core slope in outer coordinates is 0.25–0.28 against approximately 0.20 in the experiment. At 3000 and 6000 the early transport halfway between the plates was below DNS while drag was above it. Wall and interior measurements thus locate different deficiencies. Figure 12, by contrast, concerns Re = 5000 and illustrates the effect of selecting a lower-wall or two-wall numerical benchmark.

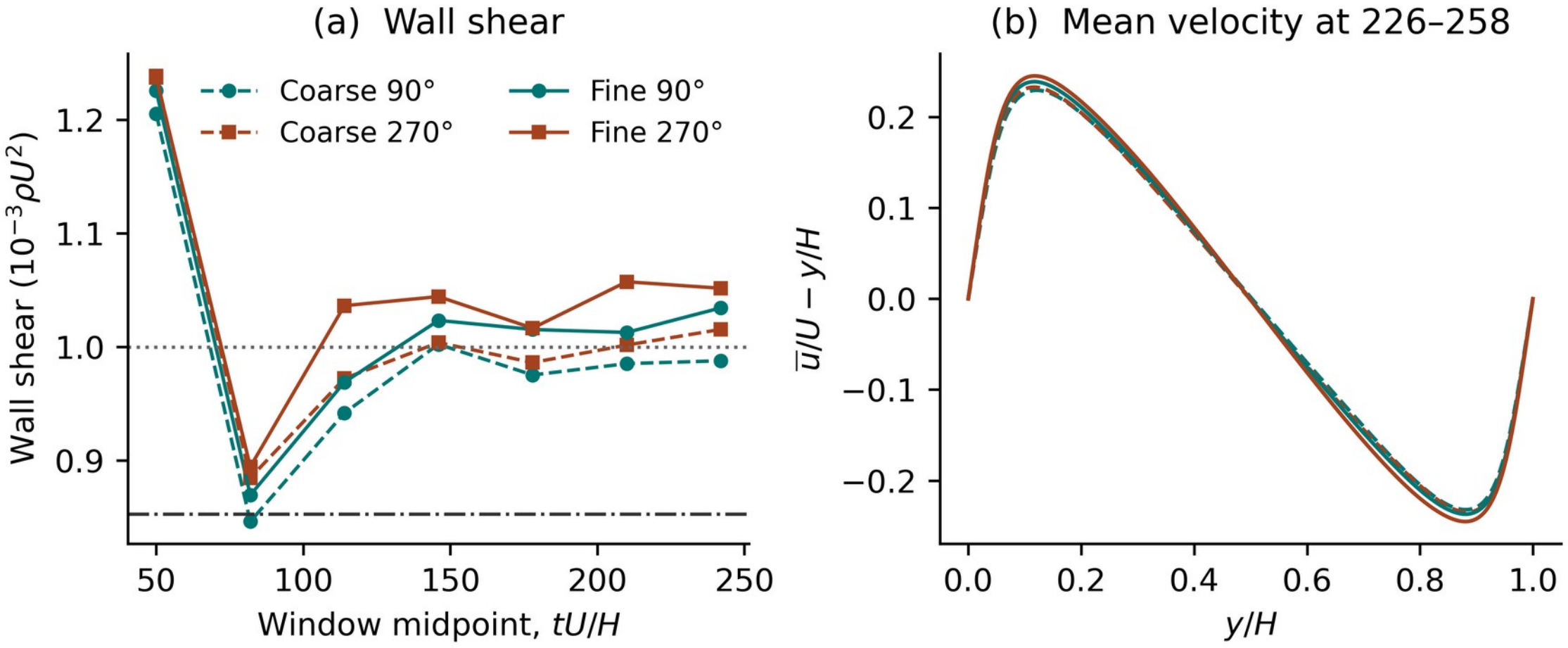

**Figure 12.** At 5000 the two benchmark lines correspond to a nearby two-wall reference and a same-$Re$, small-box lower-wall result. The right panel shows the velocity departure from the laminar line. A fair numerical percentage against the small-box reference requires extracting the simulated lower wall.

## What does the spanwise tube contribute?

At $Re = 3000$ the archive contains three fine-grid runs over the same interval, $34 \le t \le 66$. All start with the narrowed hairpin array. Two include the same tube at different spanwise placements. Table IV gives the signed flux $M$ halfway between the plates and the viscous stress at each wall in the increasing-$y$ convention. The last column measures the RMS difference across the plate separation from the matched DNS mean profile.

**Table IV. Hairpin-array control and two tube placements at $Re = 3000$ on the fine grid, $34 \le t \le 66$. Negative $M$ denotes transport toward the stationary plate.**

| Initial field | $10^3\ M$ at $y/H = 0.5$ | $10^3\ \tau^*$ lower | $10^3\ \tau^*$ upper | Profile RMS (% of $U$) |
| --- | --- | --- | --- | --- |
| Array alone | -0.6143 | 1.5339 | 1.5544 | 2.29 |
| Array + tube, 90° | -0.6573 | 1.5505 | 1.5568 | 2.46 |
| Array + tube, 270° | -0.6857 | 1.5391 | 1.5769 | 2.46 |

$M$ is dimensionless and averaged over the stated interval; wall stress is divided by $\rho U^2$. The two-wall DNS reference in these units is 0.00119894 [4].

Over $34 \le t \le 66$, adding the tube increases the magnitude of the time-averaged downward momentum flux halfway between the plates by 7.0% at 90° and 11.6% at 270° relative to the array alone. The two-wall mean stress exceeds DNS by 28.8% for the array alone, 29.6% at 90° and 29.9% at 270°. The array alone also gives the smallest profile error in this interval. A change in interior transport therefore does not establish improved agreement at the wall. The array-only history ends at 66, which limits this comparison to the early response.

The same histories test the mean momentum balance. We reconstruct the window-mean velocity from the computed flux, the endpoint change in plane-mean velocity and the imposed wall speeds using Eq. (13). Across the three initial fields the RMS difference across the plate separation from the directly averaged profile is 0.00049–0.00095% of $U$. Omitting mean acceleration raises that difference to 11.8–12.6% of $U$. This agreement measures internal momentum consistency. The DNS comparison above tests the physical prediction against independent data.

## B.2 Sensitivity to averaging interval and resolution

**Table V. Effect of simultaneous grid and time-step refinement at Re = 5000. Stress is the mean of the two walls. Ranges span the two placements.**

| Window at $Re = 5000$ | Coarse $\tau^* \times 10^3$ | Fine $\tau^* \times 10^3$ | Coarse–fine velocity RMS, % $U$ |
| --- | ---: | ---: | ---: |
| 130–162 | 1.002–1.004 | 1.023–1.044 | 0.41–0.75 |
| 162–194 | 0.975–0.986 | 1.015–1.017 | 0.49–0.64 |
| 194–226 | 0.985–1.002 | 1.013–1.057 | 0.24–0.82 |
| 226–258 | 0.988–1.015 | 1.034–1.052 | 0.58–1.00 |

Pair the same placement and window across grids before taking the grid difference. In the final window at 5000 the fine-grid stress rises by 3.6–4.7%. Its two-wall mean lies 3.5–5.2% above the nearby 5200 reference. Its lower-wall value lies 22–24% above the same-$Re$ small-box lower-wall reference. These answers use different denominators and different wall observables.

Table V compares the two continuation grids at Re = 5000. The final fine-grid production exceeds dissipation by 2.5–3.0% at 5000. Wall speeds match their prescribed values to numerical precision, while the independent momentum RMS is 0.025–0.026 $U^2/H$ and the sampled maximum tangential wall residual is 0.50–0.53 $U^2/H$. This is a material limitation of the spatially truncated calculation. Spatial resolution and time step changed together.

**Table VI. Final two-wall mean stress, signed stress differences and grid-to-grid profile errors, 226 ≤ t ≤ 258. The fine-grid differences use the coarse or reference stress as the denominator indicated.**

| $Re$ | Coarse $\tau^* \times 10^3$ | Fine $\tau^* \times 10^3$ | Fine vs. coarse, % | Fine vs. ref., % | Grid velocity RMS, % $U$ |
| ---: | ---: | ---: | ---: | ---: | ---: |
| 6000 | 0.913–0.920 | 0.943–0.962 | +2.5 to +5.3 | −1.7 to +0.3 | 0.49–0.64 |
| 7000 | 0.850–0.869 | 0.877–0.894 | +2.9 to +3.2 | −5.5 to −3.6 | 0.23–0.61 |
| 8000 | 0.785–0.796 | 0.817–0.839 | +2.7 to +6.8 | −9.2 to −6.8 | 0.36–0.78 |
| 9000 | 0.768–0.770 | 0.777–0.789 | +1.1 to +2.5 | −9.2 to −7.9 | 0.72–0.88 |
| 10,000 | 0.724–0.736 | 0.759–0.784 | +4.8 to +6.6 | −9.7 to −6.7 | 0.53–0.83 |

Both grids and both placements, 226–258. At 8000, the unforced reference simulation labeled C2 in Ref. 10 has original $Re = 2000$ which converts to 8000 here. The unforced $Re_\tau = 120$ gives $\tau^* = 0.000900$. Fine-grid velocity RMS against the benchmark is 0.99–1.77% of $U$ over the high-$Re$ cases. The last two windows still differ in fine-grid shear by up to 3.8%. Two placements sharing a background do not provide independent sampling errors. For a stronger statistical claim we would report block-length sensitivity, longer independent restarts and separate spatial and temporal refinements.

## B.3 Extension to higher Reynolds number

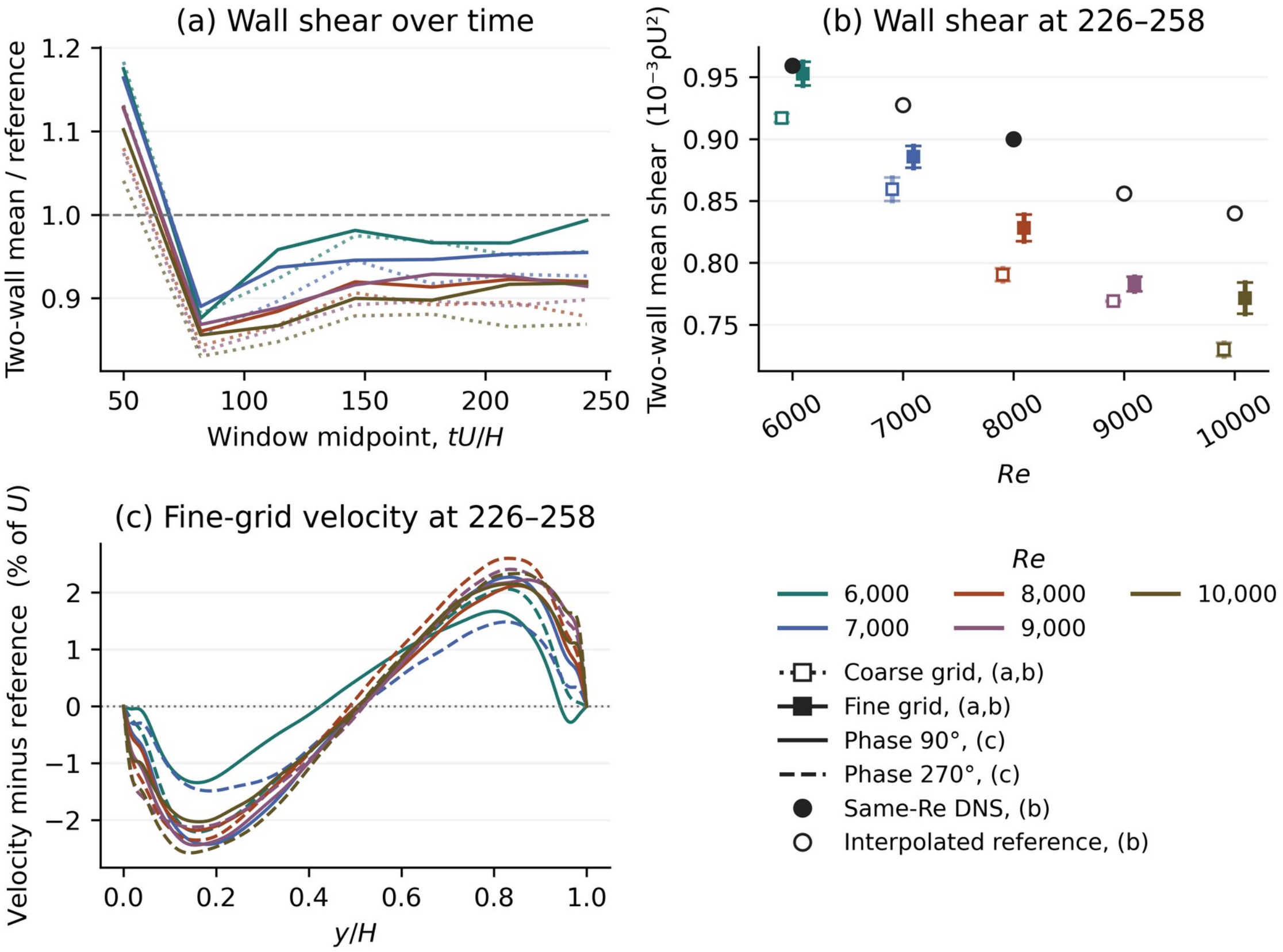

**Figure 13.** High-$Re$ comparison. Panel (a) gives the ratio of placement-averaged wall shear to reference shear by window and grid. In (b) the vertical segments span the two tube placements. Filled and open reference markers distinguish same-$Re$ DNS and interpolation. Panel (c) gives the signed profile error. The profile RMS compresses this last curve into one number and loses its wall-normal location.

Figure 13 and Table VI give the high-Reynolds-number comparisons. At $Re=6000$, the late fine-grid wall shear straddles the matched reference. At higher $Re$ both fine-grid placements fall below their respective references. At 8000, the mean profile comparison uses an interpolated curve even though the drag comparison uses a matched DNS. Keeping separate source labels for these two quantities is essential when interpreting the figure.

## C. Sensitivity to initial placement at Re = 1500

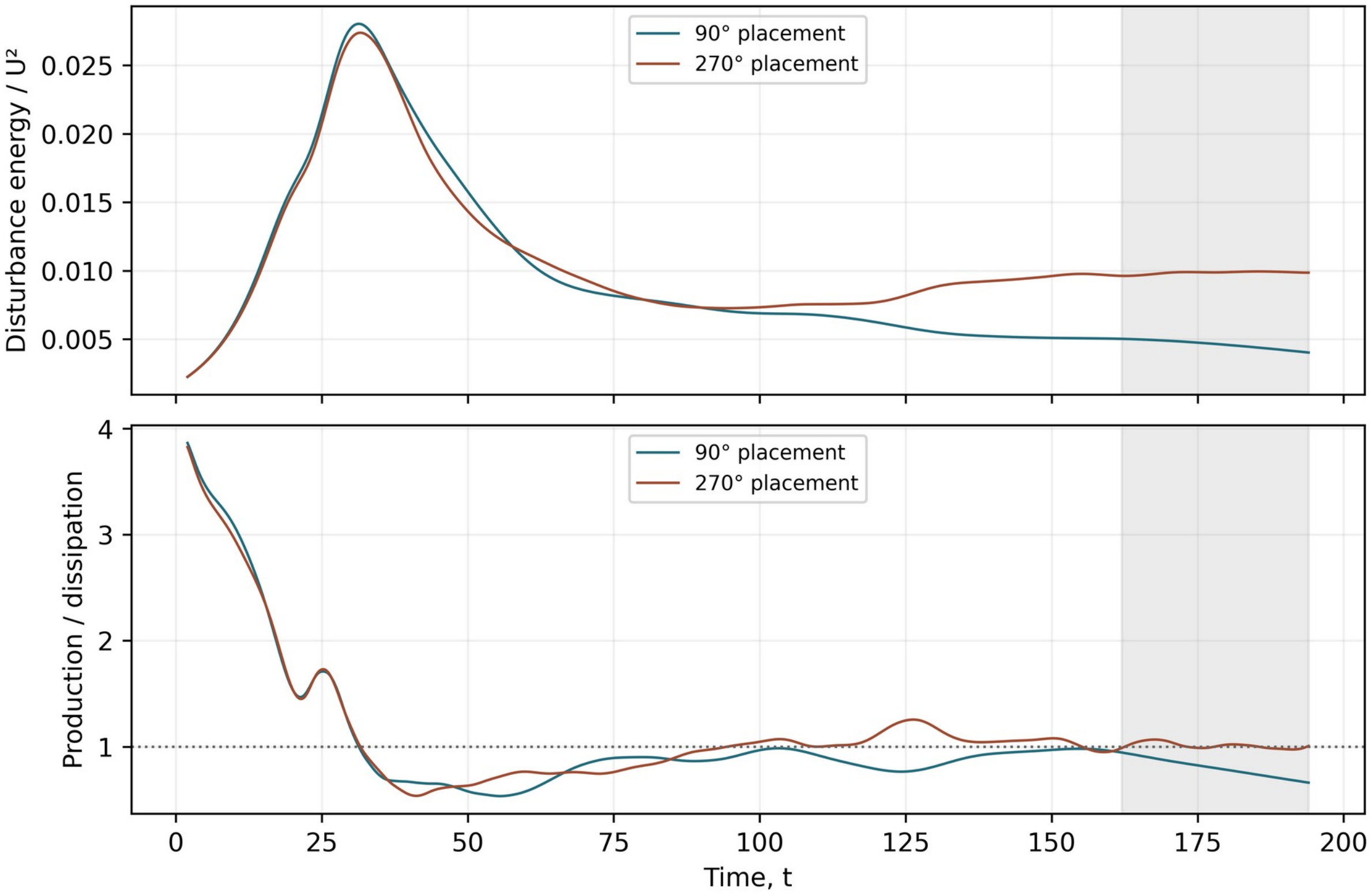

Figure 14. Disturbance energy and instantaneous production-to-dissipation ratio at Re = 1500 for the two tube placements. The dotted line marks equality of production and dissipation. Shading marks the late interval used for comparison with the reference wall stress.

Figure 14 follows energy production and dissipation in both placements. The two placements give different finite-time outcomes in the same periodic box. From t = 162 to 194 the disturbance energy of the 90° case falls from 0.00502 to 0.00402 in wall-speed units squared. Its mean production-to-dissipation ratio is 0.81 and its two-wall shear lies 31.6% below the approximate reference. For the 270° placement the energy rises slightly, from 0.00962 to 0.00986, the ratio is 1.01 and the shear lies 2.5% below the same reference. These paired histories explain why the lower Reynolds number deserves separate treatment. Determining transition onset or a survival probability would require longer records, independent perturbations and a domain-size study. For these same placements the RMS errors in the mean velocity profile are 4.38% and 0.64% of U, respectively. The joint change in energy, mean velocity and drag is consistent with different degrees of turbulent development within this finite observation window.

## D. Plane Couette flow at Re = 10,000

Figure 15 compares both tube placements with the reference for the highest Reynolds number studied. We interpolate the two-wall stress and each velocity ordinate separately in log(Re) between the Tokyo DNS cases at 8600 and 12,800 [4,9]. The resulting reference stress is $0.00084011\rho U^2$. The two source domains differ in horizontal extent (Sec. II C.2).

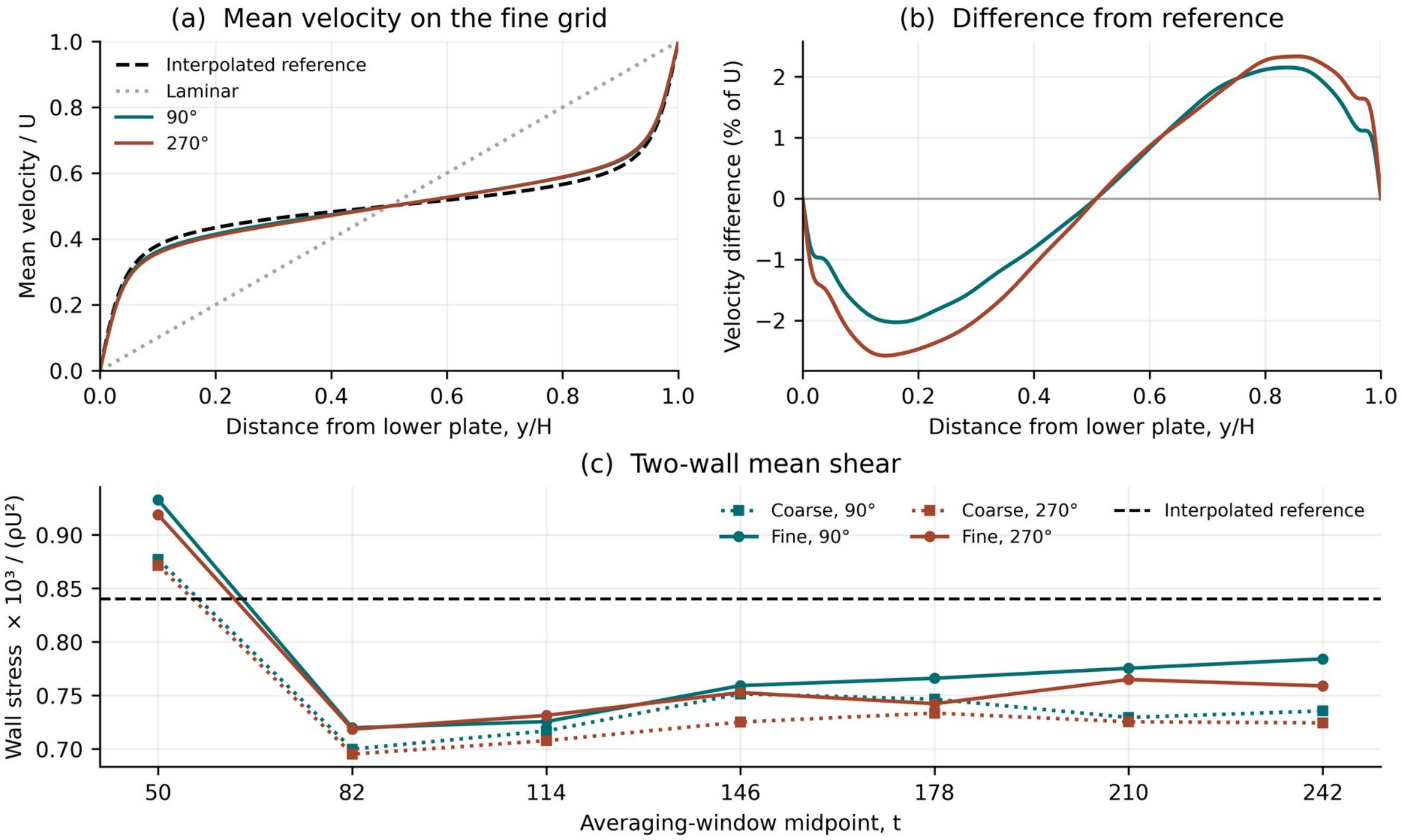

**Figure 15.** Mean streamwise velocity, signed profile difference and two-wall mean shear at Re = 10,000. Panels (a) and (b) average the fine-grid velocity over $226 \le t \le 258$. Panel (c) shows coarse and fine results averaged over consecutive 32H/U windows. The reference is interpolated in Reynolds number.

In the final window, the 90° and 270° fine-grid stresses are $0.00078414\rho U^2$ and $0.00075893\rho U^2$, respectively, or 6.66% and 9.66% below the reference. The corresponding profile RMS errors are 1.49% and 1.77% of U. Figure 15(b) locates the largest sampled profile departures: +2.15% of U at y/H = 0.837 for 90° and −2.58% at y/H = 0.143 for 270°.

Joint grid and time-step refinement raises mean shear by 6.6% at 90° and 4.8% at 270°, moving both stresses toward the reference. The profile RMS errors increase from 1.04% and 1.05% on the coarse grid. Thus a refinement that improves the wall derivative can simultaneously increase disagreement in the interior. These two resolutions leave the converged shear undetermined.

## Instantaneous structure at Re = 10,000

Figure 16 follows the 90° coarse-grid run through the end of the final averaging interval. It uses the same threshold and visualization grid as the lower-Reynolds-number fields in Figs. 5 and 7. The surface in each column identifies rotation-dominated regions. The two sections below it show the signed streamwise vorticity and the local streamwise velocity departure at the same instant.

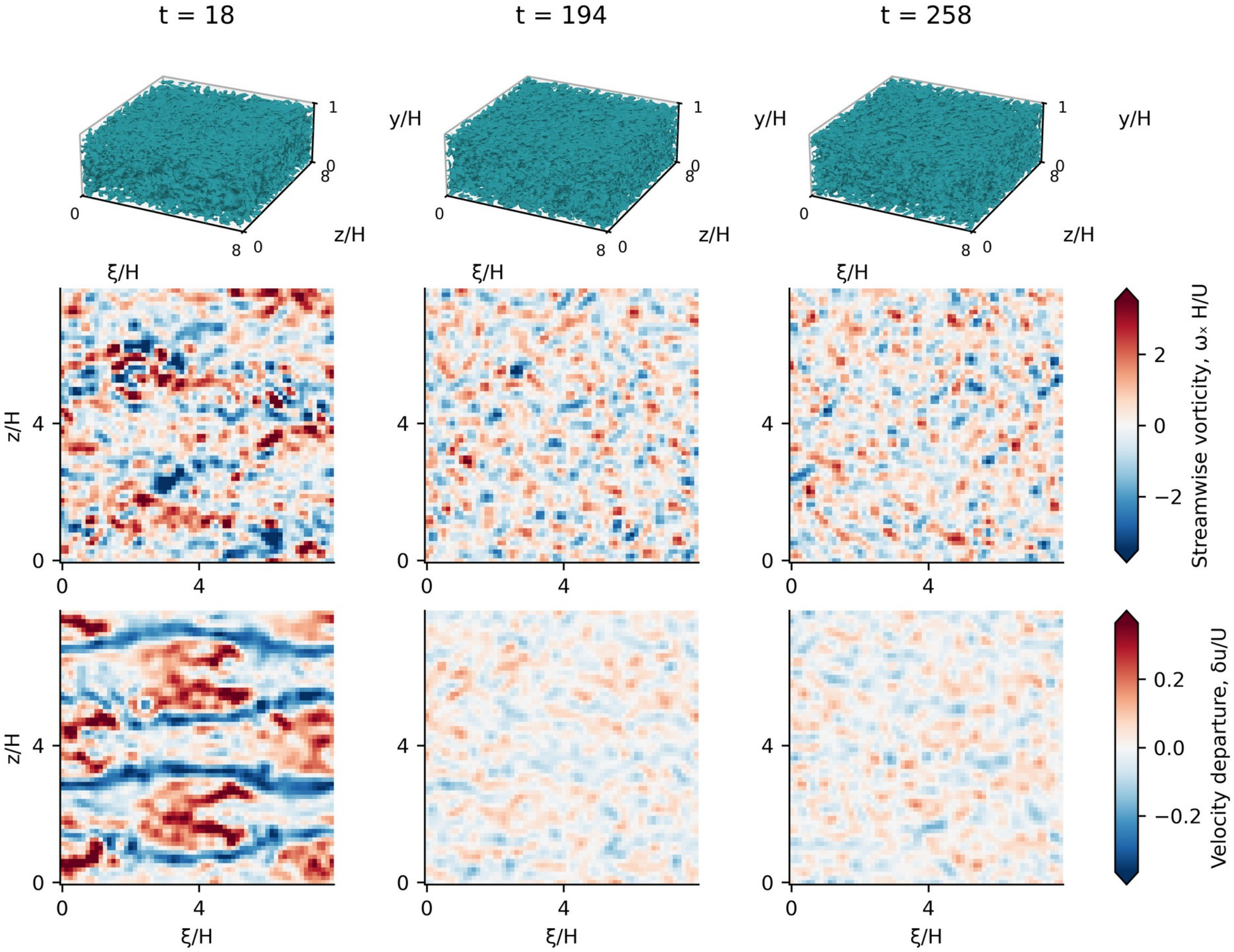

**Figure 16.** Instantaneous fields at Re = 10,000, coarse grid, 90° placement. Top row, surfaces of $QH^2/U^2 = 0.05$ in the $8H × 8H$ periodic cell, with wall-normal height enlarged. Middle and bottom rows, $ω_xH/U$ and $δu/U$ at $y/H = 0.25$. Each row of sections uses a common symmetric color scale, clipped at the pooled 99th percentile of absolute values. The streamwise coordinate $ξ$ translates with the solver.

At $t = 18$, 194 and 258 the fraction of the box above the rotation threshold is 39.7%, 37.7% and 37.7%, respectively. At $t = 258$ the plane RMS of streamwise vorticity at $y/H = 0.25$ is 0.89 U/H and the signed plane-mean wallward flux per unit mass there is $0.690 × 10^{−3}U^2$. At $t = 194$ the Re = 10,000 case gives $0.706 × 10^{−3}U^2$ at the same height; the same coarse grid and placement at Re = 6000 give $0.794 × 10^{−3}U^2$ and an occupied volume fraction of 35.7%. At this common instant the higher-Re case occupies more volume at the threshold (37.7%) while carrying less net wallward momentum. The snapshots establish the presence of organized rotation at late times. Establishing individual hairpin identity would require tracking.

## IV. Discussion

Mean profile and wall derivative. At $Re = 3000$ the late profiles differ from DNS by at most 1.28% of the imposed speed in RMS error across the plate separation, yet the initial placements give wall stresses on opposite sides of the reference. Earlier in the same study the stress was roughly 30% high even when the profile error was small. A profile norm weights the interior of the gap, whereas wall stress depends on a derivative at each plate. A fair comparison therefore specifies wall, averaging interval, domain and resolution.

Reynolds-number dependence of wall slope. Let $\tau^*$ denote the mean of the two wall-shear magnitudes divided by $\rho U^2$. The dimensionless wall slope, averaged over both plates with $y$ increasing in the same direction, is $Re\ \tau^*$. For the 90° placement this slope rises from 4.36 at $Re = 4000$ to 4.88 at 5000 and 5.58 at 6000. The 270° placement gives 4.36, 4.93 and 5.56. Thus the steeper near-wall profiles in Figure 11 coexist with decreasing normalized shear because the factor $1/Re$ in the viscous stress more than offsets the increase in slope. These comparisons describe the fixed grid and averaging window. The separate grid study in Table V shows how refinement shifts the stress at 5000.

**Spatial and temporal resolution.** The two continuation grids use 37 and 49 wall-normal points and retain horizontal Fourier modes through indices 16 and 22, respectively. The time step also decreases from 0.125 to 0.0625 in units of $H/U$. At $Re = 10,000$ this combined refinement raises the final two-wall mean shear by 6.6% at 90° and 4.8% at 270°, although the two grids’ mean velocity profiles differ by only 0.53% and 0.83% of $U$ in RMS. The two comparisons give no separate estimate of spatial and time-step error. Independent refinement is particularly important for wall shear and for vorticity and $Q$, all of which depend on velocity gradients.

**Duration of the runs.** The common coarse-grid comparison averages $162 \leq t \leq 194$. The longer runs reach 258 and use a final window of 32 time units. Even on the finer grid, the two-wall mean shear changes by 3.8% between the last two windows at $Re = 6000$ for the 90° placement. At $Re = 1500$ one placement is still losing disturbance energy. These finite records leave the long-time mean shear and the eventual fate of that disturbance uncertain. Longer independent runs and averages over successively longer intervals would quantify the sampling variability. A larger periodic box would also test the influence of domain size at low Reynolds number.

Scope of applicability and choice of elements. The present evidence concerns incompressible smooth-wall plane Couette flow, without imposed mean pressure gradient, for $Re = 1500–10,000$ using the full gap and relative wall speed, in an $8H \times 8H$ horizontal periodic cell. The agreement obtained at selected Reynolds numbers and finite averaging windows is not a universal validation of a vortex-based closure. The remaining wall momentum residual, drag sensitivity to simultaneous grid and time-step refinement, finite averaging and benchmark differences limit even the Couette conclusions. The proposed exact coordinate reduction has not yet been implemented.

Pressure gradients and separation. In a spatially developing boundary layer, strong adverse or favorable pressure gradients change the mean shear, outer-layer organization and energy production; history effects can be significant even before separation [19,25]. Rapid acceleration may suppress regeneration or lead toward relaminarization. Strong adverse gradients can cause reversed flow and separation, for which the wall-normal momentum flux, streamwise development and separation/reattachment dynamics cannot be represented by a locally parallel Couette balance or by assuming the present hairpin geometry persists. A separate computation must include the imposed external pressure distribution, streamwise development and suitable inlet/outlet conditions, and must test the momentum defect, separation location, wall stress and transport against independent measurements or DNS. The present results give no quantitative limit in pressure-gradient strength.

Curvature and roughness. Curvature changes both the admissible velocity geometry and the momentum equation (including centrifugal effects); convex and concave walls need not support the same organization. A curved-wall formulation must enforce no slip and pressure compatibility on the actual surface and resolve the altered normal momentum transport. Rough walls additionally require no slip on the roughness geometry, or a separately validated representation of its effect, and a balance that includes pressure/form drag as well as viscous drag. The height and geometry of roughness relative to viscous and outer length scales matter [26]. The planar smooth-wall templates and the present viscous-stress comparison do not establish either a curvature or a roughness correction. Neither geometry has been validated here.

High-Reynolds-number zero-pressure-gradient boundary layers. Even with zero mean pressure gradient, a developing boundary layer is not plane Couette flow. Very-large-scale motions and their near-wall modulation contribute to energy and stress [20–23]. A fixed number of initial elements and the finite Couette periodic box cannot establish that the low-wavenumber spectral range or its influence on wall shear is captured at very high Reynolds number. The Reynolds numbers here use outer Couette scales, not the friction Reynolds number of a boundary layer. A credible extension requires independently varied domain lengths, resolved wall and outer scales, longer statistically converged ensembles, and comparisons of energy and momentum-flux spectra as well as mean velocity and skin friction. No claim is made that the reported drag errors apply to high-Re boundary layers.

These tests would retain the transferable principle of constructing an admissible initial field and determining its subsequent motion from the instantaneous equations. They may require additional axial vortex pairs in pipes or different disturbances in accelerating and separating layers. The geometry of the initial field would be specified and varied as a controlled input rather than imposing a stress profile or prescribed vortex motion. Only the resulting independently verified dynamics and transport could establish the range of applicability.

## V. Conclusions and future work

The present plane Couette calculations demonstrate how the resolved velocity field supplies the transport term in the mean streamwise momentum balance without prescribing a turbulence model. No exact element-coordinate closure has been demonstrated. Starting from the hairpins and spanwise tube, the unsteady Navier–Stokes solution gives the instantaneous three-dimensional velocity. We average its streamwise component over the periodic directions and the sampling interval to obtain the mean velocity profile for comparison with DNS. Its derivative at each plate gives the corresponding wall shear. As a separate check, Eq. (13) reconstructs the profile from the computed momentum flux, the change in mean velocity across the interval, and the imposed plate speeds. At $Re = 3000$, for three initial fields over $34 \le t \le 66$, the reconstructed and directly averaged profiles agree to within 0.00095% of $U$ in root-mean-square difference. This verifies the internal momentum balance. The independent DNS comparisons below test physical accuracy.

The element geometry affects the transport. Adding the wavy spanwise tube to the four-hairpin array increases the magnitude of the downward momentum flux averaged over $34 \le t \le 66$ halfway between the plates by 7.0% or 11.6% at $Re = 3000$, depending on placement. Faster fluid descends and slower fluid rises. At one quarter of the plate separation above the lower wall, regions above the selected $Q$ threshold account for 31% of the signed net flux at the late instant examined. The surrounding velocity field therefore makes a substantial contribution to transport.

For the later comparison at $Re = 3000$, the 90° placement gives a mean-profile RMS error of 1.28% of $U$ and a signed two-wall shear error of −2.8%. The corresponding errors at 270° are 0.85% and +5.0%. Agreement in the mean profile is encouraging, but a derivative at a plate provides a more demanding test. At $Re = 1500$, the lower energy production and larger profile and shear errors of the 90° case indicate a decaying disturbance over the observed interval. The other placement maintains near balance over that interval. This sensitivity makes Couette flow a useful setting for a future transition study with longer observations, additional initial conditions and a box large enough to accommodate turbulent bands.

At 4000, 5000 and 6000, both placements produce increasingly steep mean wall gradients as Reynolds number rises, while normalized wall shear falls. At 6000 the mean-profile RMS error is 1.08–1.24% of $U$. At 4000 the stress agrees within 0.7% with same-Reynolds-number DNS. The 5000 two-wall reference is at 5200. At the same late instant, the volume above the fixed rotation threshold grows from 33.6% to 35.7% between 4000 and 6000, while the net wallward flux at one quarter of the plate separation decreases. Rotation alone therefore gives an incomplete account of transport. Repeated sampling on independently refined grids would establish how strongly their spatial distribution depends on Reynolds number.

For the configurations tested here, the tube-placement experiment quantifies how a change in the initial vortical field changes early momentum transport. The reconstructed profile tests the resolved momentum balance, and the DNS comparison tests the physical prediction. At $Re = 10,000$ the finer-grid profile error is 1.49–1.77% of $U$, yet shear is 6.7–9.7% below the interpolated reference. The proposed element-coordinate reduction introduced in Sec. I gives a specific next test: advance the structure parameters directly, measure the momentum residual outside their admissible velocity variations, and predict both the mean profile and wall shear at a Reynolds number reserved for validation. Such a test would establish how much of the transport the structure parameters themselves can predict.

# Supplementary Material

The supplementary material includes a supplementary information file (SI.pdf) that describes the data and the machine-readable archive. The two run directories cover Re = 1500–6000 and 6000–10,000. Their overlap at 6000 is one case. The README file in the archive lists the reproduction commands and case labels. The high-Reynolds-number directory also contains the four Re = 10,000 field snapshots and the scripts and data for Figs. 15 and 16.

The archive contains the seed coefficients and the modules run.py, repair.py, solver.py and integrate.py for initialization, wall repair, projection, pressure recovery and startup. The short continuations use robust.py and stable.py. The long continuations use late.py and balanced.py.

## Acknowledgments

OpenAI Codex in ChatGPT Work mode (GPT-6 model family) assisted with numerical implementation and debugging, case execution, benchmark conversion, figure preparation and manuscript revision. The author takes responsibility for the methods, data and interpretation.

## Author Declarations

## Conflict of Interest

The author has no conflicts of interest to disclose.

## Author Contributions

Tsung-Chow Su contributed Conceptualization and Supervision. He initiated the project, developed the concept and directed the research.

## Data Availability

The data that support the findings of this study are available in the article and its supplementary material. Couette_Paper_I_Data.zip contains the production inputs, solvers, sampled statistics, benchmark values and instantaneous fields. The accompanying SI.pdf identifies the files used for each comparison. CC BY 4.0 applies only to the author’s original code and simulation results. Third-party benchmark data, including processed profiles derived from the Tokyo University of Science Couette DNS database of Tsukahara, Kawamura and Shingai, are excluded from this license. Their use is governed by the original source terms. The archive contains processed comparison profiles; the original Tokyo University of Science database files are available from the source.

# Supplementary Material

Toward turbulence closure in plane Couette flow

## S1 Run protocol

Re uses the full gap H and plate-speed difference U. The archived hairpin array and shifted tube set the initial disturbance, with a near-wall curvature correction. The early Re = 3000 control keeps the hairpin array and omits the tube. Through t = 2, the solver uses Crank–Nicolson diffusion and Adams–Bashforth extrapolation of advection. At 2, the field is resampled and projected onto each continuation grid. Both grids reach 66. The original series through Re = 6000 shares a coarse endpoint of 194, and both grids at Re = 5000–10,000 reach 258. The continuations use three-stage time integration with skew-symmetric advection. The long runs use a weak implicit midpoint step for viscosity and enforce conjugate symmetry at zero spanwise wavenumber. Advection is computed in a frame translating at 0.4782U. Reported velocities are relative to the fixed plate. The two-wall mean weights both plates equally.

**TABLE S1. Wall stresses from t = 162 to 194 in units of $10^{-3}\rho U^2$.**

| Re | Tube placement | Lower plate | Upper plate | Two-wall average |
| --- | --- | --- | --- | --- |
| 1500 | 90° | 0.8860 | 0.9143 | 0.9001 |
| 1500 | 270° | 1.2814 | 1.2852 | 1.2833 |
| 3000 | 90° | 1.1719 | 1.1586 | 1.1653 |
| 3000 | 270° | 1.2498 | 1.2684 | 1.2591 |
| 4000 | 90° | 1.1086 | 1.0690 | 1.0888 |
| 4000 | 270° | 1.1029 | 1.0748 | 1.0889 |
| 5000 | 90° | 0.9740 | 0.9766 | 0.9753 |
| 5000 | 270° | 0.9780 | 0.9944 | 0.9862 |
| 6000 | 90° | 0.9222 | 0.9395 | 0.9308 |
| 6000 | 270° | 0.9211 | 0.9313 | 0.9262 |

## S2 Machine-readable records

The data archive provides both Couette disturbance components as separate Fourier arrays in seeds.npz. The wavy tube comes from a Gaussian potential aligned with its centerline. Its streamwise and wall-normal width parameters are 0.30H and 0.12H. The Couette CSV files give wall shear by averaging interval, profiles at 301 points, and checks of energy and momentum. The NPZ histories store sampled plane averages and disturbance energy. The archive includes the solvers, analysis scripts, and instructions to rerun the cases from the supplied fields.

## S3 High Reynolds number runs

**TABLE S2. Individual plate stresses at $t = 226–258$. Values are in units of $10^{-3}\rho U^2$.**

| Re | Placement | Coarse lower | Coarse upper | Coarse mean | Fine lower | Fine upper | Fine mean |
|---|---|---|---|---|---|---|---|
| 6,000 | 90° | 0.9140 | 0.9129 | 0.9135 | 0.9518 | 0.9728 | 0.9623 |
| 6,000 | 270° | 0.9374 | 0.9034 | 0.9204 | 0.9342 | 0.9522 | 0.9432 |
| 7,000 | 90° | 0.8436 | 0.8563 | 0.8499 | 0.8830 | 0.8708 | 0.8769 |
| 7,000 | 270° | 0.8629 | 0.8752 | 0.8690 | 0.8940 | 0.8945 | 0.8943 |
| 8,000 | 90° | 0.7879 | 0.7826 | 0.7853 | 0.8428 | 0.8349 | 0.8389 |
| 8,000 | 270° | 0.7871 | 0.8042 | 0.7957 | 0.8150 | 0.8197 | 0.8173 |
| 9,000 | 90° | 0.7643 | 0.7750 | 0.7697 | 0.8058 | 0.7716 | 0.7887 |
| 9,000 | 270° | 0.7757 | 0.7612 | 0.7684 | 0.7733 | 0.7805 | 0.7769 |
| 10,000 | 90° | 0.7368 | 0.7343 | 0.7356 | 0.7887 | 0.7796 | 0.7841 |
| 10,000 | 270° | 0.7331 | 0.7158 | 0.7244 | 0.7681 | 0.7498 | 0.7589 |

**TABLE S3. Coarse–fine comparisons at $t = 226–258$. Each range spans both tube placements. The turbulent-shear RMS is the full-gap RMS difference between the window-averaged turbulent shear stresses $-\rho\langle u_d v_d\rangle$ (time-averaged; equivalently $-\rho U^2 M$ averaged over the window) on the two grids, expressed in units of $10^{-3}\rho U^2$.**

| Re | Wall-shear change (%) | Coarse–fine velocity RMS (% of U) | Fine vs. reference velocity (% of U) | Turbulent-shear RMS ($10^{-3}\rho U^2$) |
|---|---|---|---|---|
| 6,000 | +2.48 to +5.35 | 0.49–0.64 | 0.99–1.40 | 0.035–0.089 |
| 7,000 | +2.90 to +3.17 | 0.23–0.61 | 1.02–1.61 | 0.019–0.088 |
| 8,000 | +2.72 to +6.83 | 0.36–0.78 | 1.47–1.73 | 0.049 |
| 9,000 | +1.10 to +2.47 | 0.72–0.88 | 1.64–1.66 | 0.016–0.052 |
| 10,000 | +4.76 to +6.60 | 0.53–0.83 | 1.49–1.77 | 0.014–0.027 |

## Reference profiles and stresses

The Re = 6000 profile uses Lee and Moser. The higher-Re velocity reference curves use linear interpolation in log(Re) between that profile and the Tokyo University of Science Re = 8600 and 12,800 profiles. The wall-shear interpolation also uses the pre-forcing Re = 8000 DNS as an anchor. The archive records the reference type separately for wall shear and for profiles.